\documentclass[aps,prl,reprint,superscriptaddress,amsmath,amssymb]{revtex4-2}
\usepackage{graphicx}
\usepackage{bm}
\usepackage[hidelinks]{hyperref}
\usepackage{xurl}

\begin{document}
\setlength{\dbltextfloatsep}{14pt}\setlength{\textfloatsep}{14pt}

\title{Complete photonic band gap in silica glass}

\author{Hyoseok Park}
\affiliation{Department of Physics, Chungnam National University, Daejeon, Republic of Korea}
\author{Yeonsang Park}
\email{Contact author: yeonsang.park@cnu.ac.kr}
\affiliation{Department of Physics, Chungnam National University, Daejeon, Republic of Korea}

\begin{abstract}
A complete photonic band gap usually requires a material with a high refractive index. We show by calculation that a three-dimensional crystal of silica glass and air can forbid the propagation of light in all directions and for both polarizations. At the index of silica, 1.444, the gap reaches a width of 0.52\% of its center frequency. Silica and air each form a network connected throughout the crystal. In a large primitive cell, the stop bands of many weak Bragg gratings overlap in all directions. Enlarging the cell opens a narrow complete gap at an index of 1.323, comparable to that of ice.
\end{abstract}

\maketitle
Even an arbitrarily weak periodic modulation of the refractive index opens a stop band in one dimension. In three dimensions, the stop band shifts in frequency with the direction of propagation. A complete photonic band gap requires the stop bands to overlap for every direction and both polarizations~\cite{yablonovitch1987inhibited,john1987strong,joannopoulos2008photonic}. The difficulty is to achieve this overlap with a material whose refractive index is as low as that of silica glass, 1.444 at a wavelength of $1.55\,\mu\mathrm{m}$~\cite{malitson1965interspecimen}. Silica glass is particularly attractive because it is transparent in the visible and near ultraviolet, where most high-index materials absorb light~\cite{kitamura2007optical}.

Early studies widened the stop bands with high-index materials~\cite{lin1998three,blanco2000large} and reduced the shifts with lattices whose Brillouin zones are nearly spherical~\cite{yablonovitch1989photonic,yablonovitch1991photonic}. Networks with diamond symmetry yielded the widest gaps~\cite{ho1990existence,ho1994photonic,maldovan2004diamond,klatt2021gap,men2014robust} and in air retain a complete gap down to $n\simeq1.9$~\cite{chen2019observation}. Nonperiodic structures have also been investigated, many of them at low index contrast~\cite{maiwald2022control,saha2023suppression,man2005experimental,zoorob2000complete,zhang2001absolute,florescu2009designer,siedentop2024stealthy,casiulis2025gyromorphs}. Maiwald et al.\ predicted that many weak gratings distributed evenly over all directions open a complete gap at any index contrast, but in three dimensions their simulations at an index of 1.6 did not confirm one~\cite{maiwald2019limits}. Without a unit cell, moreover, one must infer from finite samples or supercells whether a gap is complete.

In a periodic crystal, by contrast, the band structure settles this question directly, and the size of the unit cell can be chosen. The gap of the diamond networks opens above the second band, but gaps can also open between higher bands~\cite{sozuer1992photonic}. In two dimensions, a supercell can indeed reduce the required index contrast~\cite{cerjan2017complete}. In three dimensions, Itin increased the number of bands below the gap from 30 to 136 and obtained a complete gap at $n=1.547$, the lowest index previously reported in a band calculation. Larger cells yielded no further improvement in that study~\cite{itin2026packing}, and the index of silica remained out of reach. How far a larger unit cell can lower the index in practice has remained an open question.

\begin{figure*}[t]
\includegraphics[width=\textwidth]{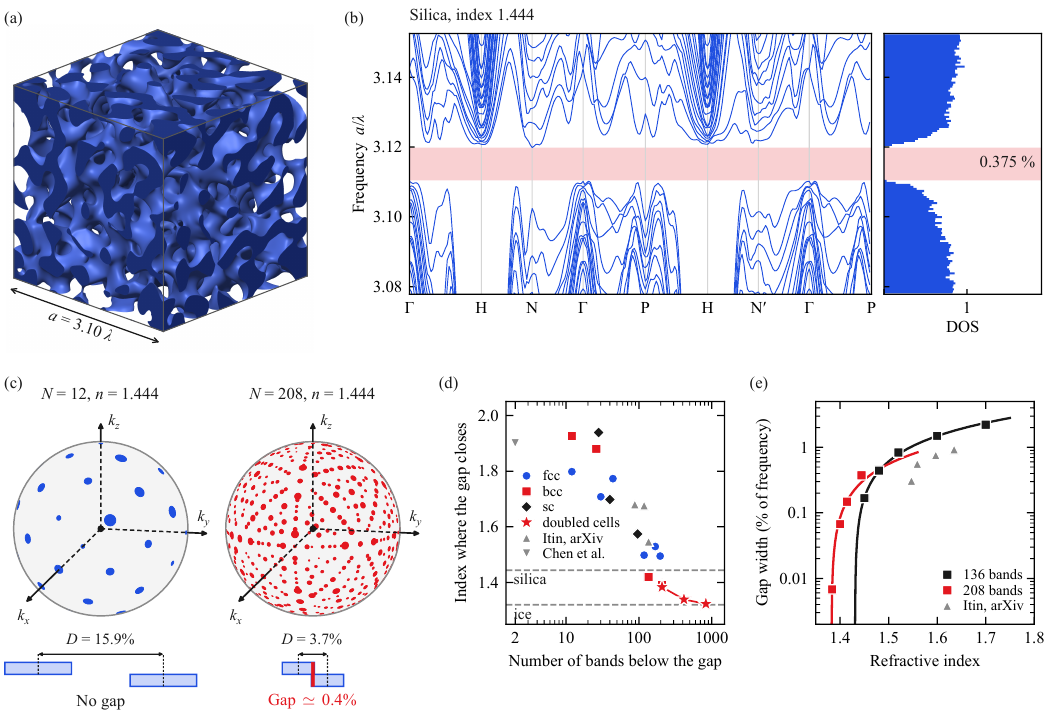}
\caption{\label{fig:crystal}Complete photonic band gap in silica and air. (a) Cubic unit cell of the crystal. (b) Bands and density of states (DOS) relative to that of a uniform medium, calculated with a finite plane-wave basis. The complete gap is shaded, and its extrapolated width is indicated. (c) Directions of the Bragg gratings with $|\bm{G}|\le2k_0(1+D)$ on the near hemisphere for $N=12$ (fcc) and $N=208$ (bcc). Larger circles represent stronger gratings. The bars show two stop bands of the estimated width displaced by $D$, and their overlap (red) is the estimated gap. (d) Estimated index at which the gap closes. Stars show the lowest index with a verified gap when the unit cell is doubled repeatedly. Gray triangles are from Refs.~\cite{itin2026packing,chen2019observation}. (e) Relative gap widths of crystals optimized at each index. The curves are fits proportional to $n-n_0$, where $n_0$ is the closing index.}
\end{figure*}

Here we show by calculation that the index at which a complete gap opens keeps falling as the unit cell is repeatedly doubled. We first obtain a complete gap of 0.375\% in a crystal of silica and air (Fig.~\ref{fig:crystal}). When we reoptimize the geometry at each index, the gap persists down to $n=1.3835$. Doubling the unit cell of this crystal and optimizing it again widens the gap in silica to 0.52\% and lowers the index at which a gap opens to 1.339. With a unit cell four times as large, this index falls to 1.323. These indices are comparable to those of water and ice~\cite{daimon2007measurement,warren2008optical}. In these crystals, many weak Bragg gratings in different directions together block the propagation of light.

\emph{Band structure of the silica crystal.}---The silica crystal of Fig.~\ref{fig:crystal}, with 208 bands below the gap, has a body-centered cubic (bcc) lattice. Silica occupies 39\% of the volume, and both silica and air are connected throughout the crystal. The cubic lattice constant is $a=3.10\lambda$, where $\lambda$ is the vacuum wavelength at the gap center, or $4.8\,\mu\mathrm{m}$ for $\lambda=1.55\,\mu\mathrm{m}$. The photonic density of states (DOS) vanishes in the gap between bands 208 and 209 [Fig.~\ref{fig:crystal}(b)].
We assumed lossless materials, since the absorption of silica is far too weak to blur the gap~\cite{supp}, and calculated the bands both by plane-wave expansion~\cite{ho1990existence,david2006fast} and on a real-space grid~\cite{johnson2001block,kottke2008perturbation}. The relative gap width increased as we refined the real-space grid, reaching 0.37\% on the finest mesh. Extrapolation to zero mesh spacing gave 0.375\%~\cite{supp}.
Both bands bordering the gap have many local extrema. A sharp maximum or minimum between sampled wave vectors could close an apparent gap. An upper bound on the group velocity limits how far a band can shift between samples. With such a bound, used before for two-dimensional crystals~\cite{hoang2009computer} and for a three-dimensional crystal~\cite{itin2026packing}, we verified for the plane-wave model that the gap remains open throughout the Brillouin zone~\cite{supp}.

\begin{figure}[!t]
\includegraphics[width=\columnwidth]{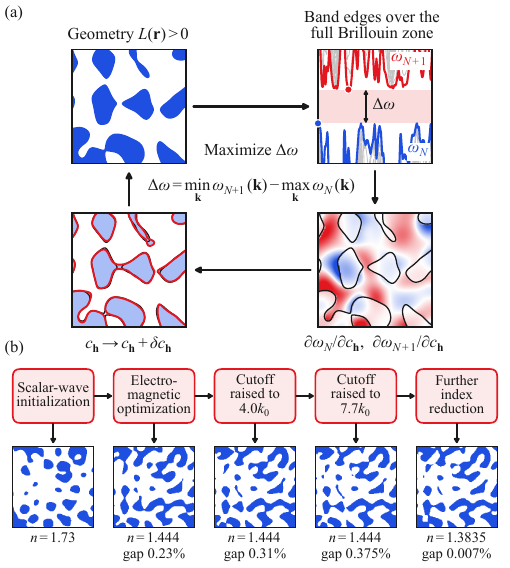}
\caption{\label{fig:design}Design of the silica crystal. (a) One optimization step, clockwise from top left: section of the unit cell with silica in blue; bands $N$ and $N+1$; difference of $|\bm{E}|^2$ between the modes at the upper and lower band edges (red, positive; blue, negative); interfaces of the crystals with 3349 (black) and 23\,726 coefficients (red). (b) Sections of the unit cell at successive stages of the search for $N=208$.}
\end{figure}

\emph{Bragg gratings and unit-cell size.}---Why does a larger unit cell open a complete band gap when the index contrast is small? A larger unit cell can reflect light in more directions, but the reflection in each direction becomes weaker. We examine how these two effects change with the size of the unit cell. When the bands of a uniform medium are folded into the Brillouin zone of the crystal, the highest frequency of band $N$ lies above the lowest frequency of band $N+1$, because the Bragg condition is met at different frequencies in different directions. A periodic modulation of the permittivity pushes the two bands apart by Bragg reflection. A complete gap opens only if this separation exceeds the original overlap.

\looseness=-1 The width $D$ of the overlap, relative to its center frequency, depends only on the lattice and on $N$~\cite{itin2026packing}. Here $N$ is the number of bands below the gap per primitive cell, counting both polarizations. The two bands overlap by 16\% for the face-centered cubic (fcc) lattice with $N=12$, but by only 3.7\% for the bcc lattice with $N=208$.

How much weaker, then, does the Bragg reflection that separates the two bands become? Each pair of reciprocal lattice vectors $\pm\bm{G}$ in the Fourier series of the permittivity $\epsilon$ corresponds to one Bragg grating. With the Fourier coefficient $\epsilon_{\bm{G}}$ and the average permittivity $\langle\epsilon\rangle$, this grating opens a stop band with a relative width of about $|\epsilon_{\bm{G}}|/\langle\epsilon\rangle$. By Parseval's theorem,
\begin{equation}\label{eq:contrast}
 c^2=\left\langle\left(\frac{\epsilon}{\langle\epsilon\rangle}-1\right)^2\right\rangle
 =\sum_{\bm{G}\ne0}\frac{|\epsilon_{\bm{G}}|^2}{\langle\epsilon\rangle^2}.
\end{equation}
Once the permittivities and volume fractions of the two materials are fixed, this sum does not depend on the shape of the interface, so each stop band narrows as more gratings share it. For a crystal made of a material of index $n$ and air, the rms contrast $c$ is at most $(n-1/n)/2$. This maximum is 0.38 for silica, and our crystal has $c=0.37$.

Only part of the sum in Eq.~(\ref{eq:contrast}) contributes to the reflection of light traveling in a given direction. First, gratings whose period is too short cannot reflect light at the gap frequency. Let $k_0$ be the wavenumber at midgap in a uniform medium with the permittivity $\langle\epsilon\rangle$. In the crystals of Fig.~\ref{fig:crystal}(d), the components with $|\bm{G}|\le2k_0(1+D)$ hold 63--68\% of $c^2$~\cite{supp}. This is close to the share $2/\pi$ that remains in the original gratings when many sinusoidal waves with random phases are superposed and then binarized~\cite{maiwald2019limits}.

Which of these gratings contribute depends on their direction and is determined by $D$. Consider a grating whose stop band, for light traveling along $\bm{G}$, is centered at the lower edge of the overlap. If the light travels at an angle $\theta$ to $\bm{G}$, the Bragg frequency rises by a fraction $1/\cos\theta-1\simeq\theta^2/2$ and reaches the upper edge of the overlap at $\theta\simeq\sqrt{2D}$. The directions within this angle take up a fraction $\theta^2/4\simeq D/2$ of the full solid angle. Conversely, if the reciprocal lattice vectors are spread evenly over all directions, a fraction of about $D/2$ of them contributes for light traveling in any one direction~\cite{supp}.

When the coupling strengths to the different diffracted waves are added in quadrature~\cite{maiwald2019limits,supp}, the square of the relative stop-band width is about $c^2(2/\pi)(D/2)=c^2D/\pi$. Neglecting the variation of the width with direction and polarization, we use this average width to estimate how far the two bands are pushed apart. The part of the stop band that remains after spanning the overlap of the two bands is the complete gap, with a relative width
\begin{equation}\label{eq:number}
 \frac{\Delta\omega}{\omega}\simeq c\sqrt{\frac{D}{\pi}}-D.
\end{equation}
Because the stop band keeps half of its width when the overlap falls to a quarter, a unit cell with a small overlap is favored more strongly as the index contrast decreases. In this estimate, a complete gap opens at any index contrast, however small, if $D<c^2/\pi$. At the largest contrast possible with silica, the stop band for the fcc lattice with $N=12$ is 8.5\% wide, only about half of the 16\% overlap. For the bcc lattice with $N=208$, by contrast, the stop band narrows to 4.1\% but the overlap falls to 3.7\%, so that a difference of about 0.4\% is left as the band gap [bars in Fig.~\ref{fig:crystal}(c)]. The band calculation gives 0.375\%. This close agreement is partly fortuitous, because several neglected effects tend to cancel~\cite{supp}.

In Fig.~\ref{fig:crystal}(c), a few strong gratings stand out at $N=12$, whereas many weak gratings are densely distributed over the sphere at $N=208$. Maiwald et al.\ described this competition in quasicrystals in terms of the number of Bragg gratings of equal strength~\cite{maiwald2019limits,maiwald2022control}. In a periodic crystal, it can be described by the band overlap $D$, which can be calculated before the geometry is chosen. Figure~\ref{fig:crystal}(d) shows the index at which the gap closes for 13 unit cells in three types of lattices. The contrast $(n-1/n)/2$ at this index $n$ differs by 7\% on average from the value $c=\sqrt{\pi D}$ estimated from Eq.~(\ref{eq:number})~\cite{supp}.

Equation~(\ref{eq:number}) does not contain the phases of the individual Fourier components, but the actual band edges are also sensitive to their relative phases. Coupling to waves farther from the Bragg condition can shift the band edges by an amount that scales as $c^2$~\cite{itin2026packing}. In silica, this shift can be larger than the gap, which is the small difference between two widths. At every step of the optimization, we therefore searched the entire Brillouin zone again for the extrema of the two bands. All calculations took about 1400 GPU hours~\cite{supp}.

\begin{figure}[!t]
\includegraphics[width=\columnwidth]{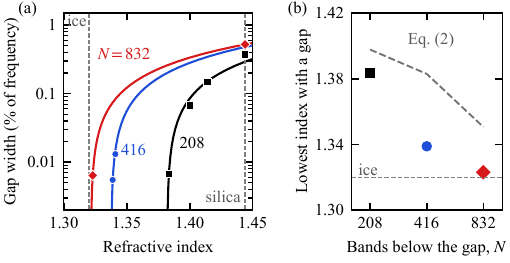}
\caption{\label{fig:double}Band gaps of crystals with repeatedly doubled unit cells. (a) Relative gap width as a function of refractive index, with fits as in Fig.~\ref{fig:crystal}(e). The dashed lines mark the indices of silica and of ice (1.32 at a wavelength of $0.4\,\mu\mathrm{m}$). (b) Lowest index with a verified complete gap. The dashed line shows the index at which the width in Eq.~(\ref{eq:number}) vanishes, and the horizontal line marks ice.}
\end{figure}

\begin{figure*}[t]
\includegraphics[width=\textwidth]{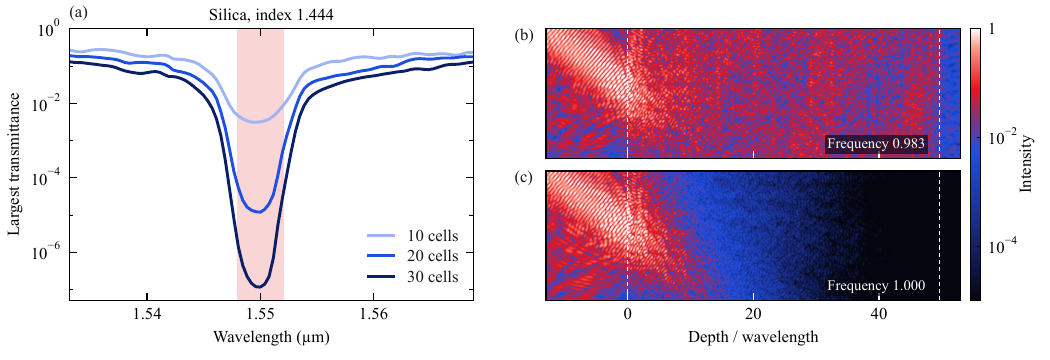}
\caption{\label{fig:slab}Transmission of light through slabs of the silica crystal of Fig.~\ref{fig:crystal}. (a) Largest transmittance over 25 in-plane Bloch vectors for three slab thicknesses. The complete gap on the computational grid is shaded. (b),(c) Intensity of a beam incident at $35^\circ$ at two frequencies relative to midgap~\cite{supp}. Dashed lines mark the slab surfaces.}
\end{figure*}

\emph{Designing the unit cell.}---In early calculations, tracking the band edges at a limited set of wave vectors gave apparent gaps down to $n\simeq1.47$, but the bands overlapped elsewhere in the Brillouin zone. Because a change of the geometry that widens the gap at one wave vector can narrow it at another, the entire zone must be searched [Fig.~\ref{fig:design}(a)]~\cite{supp}.
Level set methods were introduced to maximize the band gaps of two-dimensional crystals~\cite{kao2005maximizing} and have since been applied in three dimensions~\cite{itin2026packing}. We describe the geometry within the unit cell by the level set function
\begin{equation}\label{eq:levelset}
 L(\bm{r})=y_0+\sum_{\bm{h}}\left[
 c_{\bm{h}}\exp\!\left(2\pi\mathrm{i}\,\bm{h}\cdot\bm{r}/a\right)
 +\mathrm{c.c.}\right],
\end{equation}
where $a$ is the cubic lattice constant, $\bm{h}$ has integer components and $\mathrm{c.c.}$ denotes the complex conjugate. The dielectric occupies $L>0$, air occupies $L<0$, and $L=0$ defines the interface [Fig.~\ref{fig:crystal}(a)].
We vary $y_0$ and the Fourier coefficients $c_{\bm{h}}$ up to a wavenumber cutoff that sets their number. We fix $N$ and the lattice type in each run, choosing simple cubic (sc), bcc, or fcc. Apart from a threefold rotation axis in some runs, we impose no point symmetry.
At each step, we differentiate the eigenfrequencies of the modes at both gap edges with respect to all design variables~\cite{johnson2002perturbation} and adjust the geometry to widen the gap. Including coupling between bands near the gap allows us to handle band crossings~\cite{men2010bandgap,supp}. We search the zone with a plane-wave expansion.
We chose values of $N$ for which the overlap $D$ is particularly small~\cite{itin2026packing}. We initialized the coefficients $c_{\bm{h}}$ at random and first optimized the structure for scalar waves. We then optimized it for light, starting at $n=1.73$ and gradually reducing the index. Of the bcc structures with $N=136$, 208, 232, and 328, the one with $N=208$ gave the widest gap at $n=1.45$, close to the index of silica.

Continuing the optimization while raising the Fourier cutoff of the level set function from about $2k_0$ to $4.0k_0$ and then to $7.7k_0$ widened the gap in silica from 0.23\% to 0.31\% and finally to 0.375\% [Fig.~\ref{fig:design}(b)]~\cite{supp}. The number of coefficients rises to 3349 and then to 23\,726 for the crystal in Fig.~\ref{fig:crystal}.

\emph{Complete gaps at lower refractive indices.}---For each lattice and $N$, we fixed the best geometry found and estimated the index at which the gap closes [Fig.~\ref{fig:crystal}(d)]. This estimate falls from 1.80 for $N=12$ (fcc) to 1.39 for $N=208$ (bcc). We also obtained gaps in several larger cells with up to 576 bands below the gap, which were optimized less extensively and are not shown. Among the structures found from random starting points, $N=208$ gave both the lowest estimated closing index and the widest gap at the index of silica~\cite{supp}.
With $N=208$ fixed, we then reoptimized the geometry at each lower index [Fig.~\ref{fig:crystal}(e)]. We verified a complete gap down to $n=1.3835$, where its relative width is 0.007\%~\cite{supp}.

To lower the index further, we represent the bcc crystal with $N=208$ in a simple cubic supercell of twice its primitive-cell volume. Band folding doubles the number of bands below the gap to $N=416$ without changing the gap itself. We then lift the body-centering symmetry, allowing Fourier components that it previously forbade. Reoptimizing the geometry widens the gap in silica from 0.375\% to 0.52\% [Fig.~\ref{fig:double}(a)]. Repeating this procedure with an fcc cell doubles the primitive-cell volume once more, to $N=832$. The gap in silica does not widen further, but the lowest index at which we verified a complete gap falls from 1.3835 to 1.339 for $N=416$ and to 1.323 for $N=832$ [Fig.~\ref{fig:double}(b)], where the gaps are less than 0.01\% wide. In each case the gap is open both in the plane-wave calculation and on the finest real-space grids~\cite{supp}. The overlap $D$ decreases from 3.7\% to 3.5\% and 3.0\% in these cells, which suggests that still larger cells may open complete gaps at even lower indices.

\emph{Transmission through finite slabs.}---Inside the complete gap, transmittance decreases rapidly with slab thickness [Fig.~\ref{fig:slab}(a)]. We used the finite-difference time-domain (FDTD) method~\cite{yee1966numerical,torchfdtd} to calculate transmittance for slabs in air with (001) faces and thicknesses of 10, 20, and 30 cubic unit cells, for both polarizations and angles of incidence up to $78^\circ$. At each frequency, we plot the largest transmittance over 25 in-plane Bloch vectors. For a slab 30 cells thick, equivalent to 93 vacuum wavelengths, even this maximum is only $1.2\times10^{-7}$ at the gap center~\cite{supp}.
At $35^\circ$ incidence on a slab 16 cells thick, a beam at a frequency 1.7\% below midgap spreads through the crystal and reaches the back face [Fig.~\ref{fig:slab}(b)]. At midgap, the field decays inside the crystal [Fig.~\ref{fig:slab}(c)]. The intensity behind the slab is then about 0.001\% of that in front, compared with 6.3\% at the lower frequency.

\emph{Fabrication tolerances.}---In the silica crystal of Fig.~\ref{fig:crystal} with the gap centered at $1.55\,\mu\mathrm{m}$, about 94\% of the silica volume lies in parts thicker than $0.24\,\mu\mathrm{m}$. Two-photon laser writing has produced lines this narrow or narrower in both polymers~\cite{deubel2004direct} and silica~\cite{wen2021silica,bauer2023sinterless,chen2025low}. Because the air is connected throughout the crystal, resist or powder can escape after writing.
The most demanding requirement is uniformity. A gradual drift of about $3\,\mathrm{nm}$ in the mean position of the interface across the sample shifts the gap by its full width. The silica crystal with $N=416$ has similarly thin parts and tolerates about $4\,\mathrm{nm}$~\cite{supp}. Because all lengths scale with wavelength, this requirement is much easier to meet at millimeter wavelengths, where plastics such as polyethylene can replace silica~\cite{eiben2026millimeter}. The Supplemental Material gives further tolerances and describes a polymer crystal designed for this range~\cite{supp}. In principle, scaling the silica crystal to shorter wavelengths extends complete gaps to the visible and near ultraviolet.

\emph{Conclusion.}---Our calculations show that a larger unit cell lowers the index at which a complete photonic band gap opens, past the 1.444 of silica glass to 1.323, about that of ice. Many weak Bragg gratings acting in different directions compensate for the low index contrast. Doubling the unit cell of a crystal whose gap is already open adds Fourier components that lower the index further. The number of bands below the gap can thus be chosen alongside the lattice symmetry when designing a photonic crystal~\cite{cerjan2017complete}.

\emph{Data availability.}---The crystals, programs, and data that support this article are openly available at \url{https://doi.org/10.5281/zenodo.25601298} and \url{https://github.com/hyoseokp/glass-photonic-band-gap}.

\emph{Conflict of interest.}---The authors declare no competing interests.

\emph{AI use disclosure.}---The authors used Anthropic Claude Opus 5.5 and 5.6, OpenAI GPT-6.3 astra, and Google Gemini 4 Neon to assist with writing the optimization and analysis programs and the plotting scripts and with drafting and revising the manuscript. All numerical results came from electromagnetic solvers and analysis codes validated by the tests reported in the Supplemental Material. The authors reviewed the code and the manuscript and take responsibility for the entire content of this article.

\bibliography{refs}

\end{document}


\raggedbottom
\title{Supplemental Material for ``Complete photonic band gap in silica glass''}
\author{Hyoseok Park}
\author{Yeonsang Park}
\affiliation{Department of Physics, Chungnam National University, Daejeon, Republic of Korea}
\maketitle

\section{The crystals}\label{sec:crystals}
All crystals consist of one dielectric of refractive index $n$ in air. Absorption is neglected in all calculations of bands and slabs. Unless stated
otherwise the lattice is body-centered cubic (bcc) with a cubic cell of edge $a$. As in Refs.~\cite{kao2005maximizing,itin2026packing} the surface is given by the
zeros of a level function. The dielectric fills the region $L(\bm r)>0$, except where channels have been cut in one version of the crystal of index $1.40$ (see below). The level function is
\begin{equation}
L(\bm r)=y_0+\sum_{\bm h}\big[c_{\bm h}e^{2\pi i\,\bm h\cdot\bm r/a}+{\rm c.c.}\big].
\label{eq:level}
\end{equation}
The vectors $\bm h\ne0$ have integer components. For the bcc lattice the sum of the three components is even, for the face-centered cubic (fcc) lattice they are all even or
all odd, and for the simple cubic (sc) lattice there is no restriction. Of each pair $\bm h$, $-\bm h$ only one is listed, with $c_{-\bm h}=c_{\bm h}^*$ for the other, and only
vectors with $2\pi|\bm h|/a\le G_{\max}$ are used. The coefficients are normalized to $2\sum|c_{\bm h}|^2=1$. For the
crystals of Table~\ref{tab:cry} the coefficients of $(h_1,h_2,h_3)$, $(h_3,h_1,h_2)$ and $(h_2,h_3,h_1)$ are equal, so
that $[111]$ is a threefold axis. The structures have no other point symmetry and no inversion center; only their lattice
is cubic. A crystal is defined completely by $n$, $y_0$, the list of $\bm h$, ${\rm Re}\,c_{\bm h}$ and
${\rm Im}\,c_{\bm h}$ and, for the version of the crystal of index $1.40$ with channels, by the channels described below. These lists are available as text files at \url{https://doi.org/10.5281/zenodo.25601298}.

The mean of the permittivity over the cell is written $\eb$, its Fourier components are $\epsilon_{\bm G}$ with $\bm G=2\pi\bm h/a$, and the rms contrast is $c=\langle(\epsilon/\eb-1)^2\rangle^{1/2}$. $c_0$ is the speed of light in vacuum and $k_0$ the wavenumber in a homogeneous medium of permittivity $\eb$ at the center of the gap.
$N$ is the number of bands below the gap per primitive cell, with both polarizations counted, and $k_n$ is the radius of
the sphere in reciprocal space that holds $N$ free states per primitive cell, $(k_na)^3=6\pi^2N$ for the bcc lattice.
Energies are given as $E=[\omega/(c_0k_n)]^2$. For a gap between the edges $E_N$ and $E_{N+1}$ the relative width in energy is
$g=2(E_{N+1}-E_N)/(E_{N+1}+E_N)$. The relative width in frequency, which is used in the Letter, is
\begin{equation}
\frac{\Delta\omega}{\omega}=2\,\frac{\omega_{N+1}-\omega_N}{\omega_{N+1}+\omega_N}=\frac{g}{1+(1-g^2/4)^{1/2}},
\label{eq:freq}
\end{equation}
which is approximately $g/2$ for a narrow gap.

\begin{table*}
\caption{\label{tab:cry}The crystals with a threefold axis. The period $a$ is given in vacuum wavelengths $\lambda$ at
the center of the gap. The rows on the geometry were obtained from
the level function; the lengths have an error of about $0.001a$. The passage is the diameter of the largest sphere that
can move through the whole network in all three directions. The share of the solid thinner than $t$ is the part of its volume that is not reached by a sphere of
diameter $t$ lying in the solid.}
\begin{ruledtabular}
\begin{tabular}{lcccc}
 & Index 1.52 & Silica, 1.444 & Index 1.4142 & Index 1.40 \\ \hline
Bands below the gap, $N$ & 136 & 208 & 208 & 208 \\
Coefficients $c_{\bm h}$ listed & 2160 & 23\,726 & 479 & 1731 \\
$G_{\max}/2k_n$ & 2.0 & 3.85 & 1.06 & 1.6 \\
$y_0$ & $-0.4121$ & $-0.3732$ & $-0.3113$ & $-0.3295$ \\
Volume fraction of the solid & 0.383 & 0.387 & 0.399 & 0.404 \\
Mean permittivity $\eb$ & 1.502 & 1.420 & 1.399 & 1.388 \\
Contrast $c$ & 0.424 & 0.372 & 0.350 & 0.339 \\
Period $a/\lambda$ & 2.623 & 3.102 & 3.124 & 3.135 \\
Closed air bubbles per primitive cell & 0 & 0 & 1 & 1 \\
Volume of the bubbles, share of the crystal & -- & -- & $0.085\%$ & $0.068\%$ \\
Thinnest wall between bubble and open air & -- & -- & $0.041a$ & $0.060a$ \\
Passage through the solid & $0.074a$ & $0.064a$ & $0.065a$ & $0.067a$ \\
Passage through the air & $0.113a$ & $0.097a$ & $0.102a$ & $0.096a$ \\
Share of the solid thinner than $0.05a$ & $1\%$ & $6\%$ & $2\%$ & $3\%$ \\
Share of the solid thinner than $0.03a$ & $<0.1\%$ & $1\%$ & $0.2\%$ & $0.2\%$ \\
\end{tabular}
\end{ruledtabular}
\end{table*}

The solid is one connected network that extends in all three directions, and so is the air apart from the closed bubbles at the indices $1.4142$ and $1.40$.
In the crystal of index $1.40$ the bubble is centered at $(0.1181,0.1181,0.1181)a$; in the version with channels the solid is removed from three straight cylinders of radius $0.02a$ with rounded ends, which lead from this point into the open air along
$(0.1227,-0.0069,0.0236)a$ and its cyclic permutations.

\section{Search}\label{sec:search}
In the search and in the plane-wave program the surface is smoothed on a small scale, so that the matrix elements have well-defined derivatives with respect to the parameters. The volume
fraction of the solid at a point is taken as $\frac12\{1+{\rm erf}[L/(\sqrt2\,\sigma\gamma)]\}$ with $\sigma$ equal to $0.35$ spacings of the grid on which $L$ is calculated. Here $\gamma$ is the modulus of $\nabla L$,
to which a small constant is added in quadrature so that it does not vanish. The Fourier
coefficients of this function are corrected for the smoothing. They are therefore those of the sharp surface $L=0$ to a good approximation.

For a crystal given by the real parameters $z=(y_0,{\rm Re}\,c_{\bm h},{\rm Im}\,c_{\bm h},n^2)$ we calculate the modes next to the gap at a set of up to
about 3200 Bloch vectors, together with all their first derivatives with respect to the parameters. For each Bloch vector
the derivative of the band operator with respect to the parameter $z_d$ is a Hermitian matrix $B_{\bm k,d}$ between the selected states. After a
small change $\delta z$ the mode energies are, to first order in $\delta z$, the eigenvalues of
\begin{equation}
H_{\bm k}(\delta z)={\rm diag}(E_{\bm k,j})+\sum_d\delta z_d\,B_{\bm k,d}.
\end{equation}
Crossings and degeneracies of the bands need no special treatment in this form. The step $\delta z$ is the one that maximizes
$\min_{\bm k}E_{\bm k,N+1}-\max_{\bm k}E_{\bm k,N}$, calculated from these eigenvalues, over the Bloch vectors of the set
under the condition $|\delta z|\le\ell$ with an adjustable step length $\ell$. At the changed crystal the bands are then calculated in the whole zone, on a
mesh, at 300 random Bloch vectors, and by ascents from up to 200 local maxima of band $N$ and descents from as many minima
of band $N+1$. The Bloch vectors that spoil the step are added to the set at the old crystal, and the step is determined
again until more than half of the increase promised by the matrix model is realized in the whole zone. If this cannot be
reached, $\ell$ is reduced. When the gap is larger than a small given value, the refractive index is lowered in the same step, so
that a search follows a line of constant small gap to lower index; for the crystals at fixed index $n^2$ is not varied and the gap itself is
maximized. The zone of the final crystals was searched again at the cut-off $2.6k_n$ on three meshes centered at $\Gamma$, $\bm k=0$, with $8$, $12$ and $14$ points per axis ($10$, $14$ and $16$ for $N=136$) and at $1000$ random Bloch vectors, followed by ascents and descents.

The lattice and $N$ are fixed in a search. Starting points were random coefficients with a weight that is a Gaussian in $|\bm G|$ around $0.96\times2k_n$ with a standard deviation of
$0.06\times2k_n$, evenly weighted shells with random phases, and crystals found before at other indices or with fewer coefficients. Some searches with $N=136$ started from
the 15 pairs of planes of type $\{600\}$ and $\{532\}$, the latter with cyclic permutations of the indices only, with which Itin began~\cite{itin2026packing}. New starting points were usually optimized
first for the scalar wave equation with $N/2$ states below the gap, which takes less time, and the best ones were continued with Maxwell's equations.
The crystal of index $1.52$ was obtained in this way from random coefficients. It does not descend from Itin's set, and neither do the crystals with $N=208$. The search for the silica crystal began with random coefficients as well. After the scalar optimization the search with Maxwell's equations started at the index $1.73$, and the crystals of the later stages follow from one another.

\begin{table}
\caption{\label{tab:fam}Best crystals of the lattices and band numbers shown in Fig.~1(d) of the Letter. $n_{\rm c}$ is an estimate of
the index at which the gap closes, $n_2$ the index at which the width in Eq.~(2) of the Letter vanishes, and $D$ the overlap in that equation in percent. The other columns refer to the crystal at the index given in the sixth column: contrast
$c$, share of $c^2$ in the shell $0.85<|\bm G|/2k_0<1.05$, number of pairs $\pm\bm G$ in the shell, effective number
$N_{\rm eff}$ of Eq.~(\ref{eq:neff}), and largest value of $|\epsilon_{\bm G}|/\eb$ in the shell.}
\begin{ruledtabular}
\begin{tabular}{lcccccccccc}
 & $N$ & $n_{\rm c}$ & $n_2$ & $D$ & index & $c$ & share & pairs & $N_{\rm eff}$ & max. \\ \hline
fcc & 12 & 1.80 & 1.93 & 15.9 & 1.796 & 0.592 & 0.47 & 16 & 10 & 0.109 \\
fcc & 30 & 1.71 & 1.81 & 12.5 & 1.706 & 0.544 & 0.63 & 52 & 20 & 0.083 \\
fcc & 44 & 1.77 & 1.79 & 12.1 & 1.793 & 0.605 & 0.39 & 34 & 17 & 0.088 \\
fcc & 118 & 1.50 & 1.55 & 6.4 & 1.516 & 0.419 & 0.41 & 115 & 56 & 0.040 \\
fcc & 168 & 1.53 & 1.47 & 4.9 & 1.540 & 0.438 & 0.37 & 205 & 80 & 0.036 \\
fcc & 196 & 1.49 & 1.50 & 5.5 & 1.520 & 0.427 & 0.34 & 205 & 91 & 0.031 \\
sc & 28 & 1.94 & 1.97 & 17.1 & 1.946 & 0.662 & 0.29 & 33 & 9 & 0.105 \\
sc & 40 & 1.70 & 1.68 & 9.3 & 1.713 & 0.541 & 0.54 & 43 & 20 & 0.075 \\
sc & 96 & 1.57 & 1.55 & 6.4 & 1.591 & 0.473 & 0.33 & 105 & 49 & 0.043 \\
bcc & 12 & 1.93 & 2.20 & 24.3 & 1.928 & 0.673 & 0.08 & 6 & 6 & 0.063 \\
bcc & 26 & 1.88 & 1.98 & 17.2 & 1.883 & 0.630 & 0.32 & 40 & 17 & 0.077 \\
bcc & 136 & 1.42 & 1.47 & 5.0 & 1.421 & 0.356 & 0.48 & 153 & 68 & 0.030 \\
bcc & 208 & 1.39 & 1.40 & 3.7 & 1.400 & 0.339 & 0.43 & 214 & 65 & 0.027 \\
\end{tabular}
\end{ruledtabular}
\end{table}

Table~\ref{tab:fam} lists the best crystals of the lattices and band numbers shown in Fig.~1(d) of the Letter. The index
$n_{\rm c}$ is obtained from the crystal at the lowest index that was verified: its gap,
extrapolated to an infinitely fine grid, is continued to zero with the slope of the gap against the index at fixed shape (for fcc with $N=12$ and $30$ the extrapolated width at the listed index is slightly negative, $-0.04$ and $-0.03\%$). Where the crystal had been verified at an index higher by about $0.01$ to $0.02$ ($N=28$, $40$, $44$, $96$ and $118$), other Bloch vectors limit the gap at the lower index. For
these crystals the whole zone was searched again at the shifted index, and the modes at the limiting Bloch vectors were calculated on the grid. The error of $n_{\rm c}$ is about $0.01$. For $N=168$ and $196$ a check of this kind did not change the value.
A threefold axis was imposed except for the fcc crystals with 118, 168 and 196 bands and the sc crystal with 96 bands, which
have no point symmetry. The values refer to the best crystals found and are thus upper estimates of the lowest possible index. The crystal with $N=136$ in the table was found in a search for the lowest index.

The gap of the crystal which Itin found at index $1.547$ is $0.31\%$ wide on his finest grid~\cite{itin2026packing}. With the same $N=136$ our crystals optimized at the indices $1.45$ and $1.48$ have gaps of $0.168\%$ and $0.442\%$ in the limit,
so that a width of $0.31\%$ is reached at an index of $1.47$; with $N=208$ and 3349 pairs it is reached at $1.444$. The two crystals with $N=136$ have 313 pairs of coefficients with $2\pi|\bm h|/a\le1.06\times2k_n$, as many as Itin's crystal. At equal $N$ the improvement by $0.08$ in the index is therefore due to the optimization and not to a more detailed description of the shape.
More coefficients widen the gap further, at index $1.52$ from $0.71$ to $0.84\%$ (313 and 2160 pairs) and for silica from $0.23$ to $0.31\%$ (479 and 3349 pairs). They also add finer details. In silica the share of the solid thinner than $0.05a$ rises from $3\%$ for 3349 pairs to $6\%$ for the 23\,726 pairs of the crystal of the Letter, and the share thinner than $0.03a$ from $0.2$ to $1\%$.
We continued the optimization of the silica crystal with 3349 pairs in two ways. In the first, with 3349, 6443, 11\,271 and 17\,764 pairs, i.e., with all components up to $2.0$, $2.5$, $3.0$ and $3.5$ times $2k_n$, the gap was maximized with plane waves at the cut-off $2.6k_n$. All four runs had the same computing time. The width calculated with these plane waves increases from $0.37$ to $0.41\%$, but in the limit of a fine grid it stays between $0.29$ and $0.31\%$ (Table~\ref{tab:grid}).
The second way led to the silica crystal of the Letter. The threefold axis was kept, and the Bloch vectors of new extrema were added to the set after every stage. Among the deformations tried were displacements of the surface along its normal $\bm\nu$ in proportion to $\sum_i\nu_i^2D_i$, where $D_i=\sum_j(\ell_i-\ell_j)V(x_j)$ with $(\ell_1,\ell_2,\ell_3)=(-1,0,1)$ and the same periodic function $V$ along three orthogonal axes $x_j$. They follow the diagonal dielectric tensor with the elements $1+D_i$, for which Maxwell's equations separate~\cite{maxwellbs2026}. The number of pairs was first 11\,271 and then 23\,726, with components up to $3.0$ and $3.85$ times $2k_n$. In the limit of a fine grid the gap is $0.375\%$ wide.

The choice of $N$ follows the criterion of Itin~\cite{itin2026packing}. Let $R_N$ be the ratio of the maximum of band $N$ to the minimum of band $N+1$ in a homogeneous medium whose bands are folded into the Brillouin zone of the lattice. A gap above band $N$ requires a ratio of the refractive indices larger than $R_N$, and values of $N$ at which $R_N$ has a local minimum are favorable. For the bcc lattice we find $R_N=1.052$, $1.038$, $1.039$ and $1.028$ for $N=136$, $208$, $232$ and $328$, all of them local minima.
At the index $1.45$ the widest gaps found with the plane-wave program at the cut-off $2.0k_n$ in one series of searches were $0.41$, $0.56$ and $0.30\%$ in energy for $N=136$, $208$ and $328$. For $N=232$ no gap was found at this index.

Among the crystals of these searches the lowest index was reached with $N=208$. The larger cells were searched with far fewer steps than those with $N=136$ and $208$, because one step takes much longer. For the best of these crystals the index at which the gap closes at fixed shape was
determined with plane waves at a cut-off of $2.3k_n$ ($2.0k_n$ for $N=576$), with a search of the whole zone at each index, but without an extrapolation to a fine grid. It is about $1.41$ for bcc and $N=328$ (estimated from a crystal with a gap of $0.04\%$ at index $1.42$), $1.438$ for fcc and $N=294$, $1.444$ for bcc
and $N=576$ and $1.460$ for fcc and $N=160$. In the same evaluation the best crystal with $N=208$ and 479 pairs of coefficients closes at $1.404$. These crystals are not included in Table~\ref{tab:fam} and Fig.~1(d) of the Letter.

In a further series we looked for wider gaps of silica in cells with $N>208$. We chose values with a small ratio $R_N$: $N=328$ and $360$ for the bcc lattice ($R_N=1.028$ and $1.031$) and $N=424$, $444$ and $458$ for the fcc lattice ($1.026$, $1.026$ and $1.029$). For $N=328$ the search continued from the best crystal found before. For each of the other values 17 runs were started from random coefficients, first for the scalar wave equation as described above. The gap has to be opened at a higher index and kept open while the index is lowered. If the index is lowered to that of silica before the gap has opened, the optimization ends at crystals in which bands $N$ and $N+1$ touch at isolated Bloch vectors.
The four crystals for which the lowest closing index was expected were then optimized at the fixed index $1.444$, with repeated restarts after small random changes of the coefficients. All four have a gap at the index of silica (Table~\ref{tab:largeN}). The restarts of one crystal led to widths that agree within $0.02$ percentage points. At the cut-off $2.6k_n$ the widths are $0.08$ to $0.10\%$, compared with $0.25\%$ for $N=208$ with the same range of Fourier components. The widest gap in these searches was thus obtained with $N=208$. Larger cells that start from this crystal are the subject of Sec.~\ref{sec:double}.

\begin{table}
\caption{\label{tab:largeN}Gaps of silica crystals (index $1.444$) with different numbers of bands $N$ below the gap. All components with $|\bm G|\le1.06\times2k_n$ are included; pairs, number of pairs of coefficients. The relative widths in frequency were calculated with plane waves at the cut-offs $2.0k_n$ and $2.6k_n$, for $N>208$ with a search of the zone on meshes with $8$ and $12$ points per axis and at $300$ random Bloch vectors, followed by ascents and descents. The crystals with $N>208$ were optimized at the cut-off $2.0k_n$.}
\begin{ruledtabular}
\begin{tabular}{lcccc}
 & & & \multicolumn{2}{c}{Gap in frequency (\%)} \\
 & $N$ & pairs & $2.0k_n$ & $2.6k_n$ \\ \hline
bcc & 208 & 479 & -- & 0.250 \\
bcc & 328 & 776 & 0.144 & 0.101 \\
fcc & 424 & 994 & 0.143 & 0.075 \\
fcc & 444 & 1042 & 0.147 & 0.100 \\
fcc & 444 & 1042 & 0.134 & 0.085 \\
\end{tabular}
\end{ruledtabular}
\end{table}

At index $1.39$ the best crystal of these searches with $N=208$ has a gap that is zero within the accuracy of the extrapolation; crystals with more coefficients have a gap down to lower indices (Sec.~\ref{sec:c1383}).

The crystals with $N=2$ have the fcc lattice and were optimized in the same way with 13 pairs of coefficients. The search led to the diamond structure. The four
components of type $\{111\}$ have equal moduli within $1\%$, those of type $\{200\}$ are smaller by a factor of more than $250$, and the combination of the phases of the $\{111\}$ components that does not depend on the
choice of the origin equals $\pi$ within $0.4\%$. The gaps
at the indices $2.0$, $2.2$ and $2.5$ are $3.1$, $7.5$ and $13.7\%$ of the frequency.

The calculations ran on the GPU cluster Hangang of the National Supercomputing Center (KISTI), whose nodes hold four NVIDIA GH200 superchips each. The search, the optimization, the checks of the band structure and the time-domain calculations of this work, including runs that led to no better crystal, took about $350$ node hours, i.e., about $1400$ GPU hours.

\section{Band structure programs and extrapolation}\label{sec:bands}
\subsection{Plane waves}
The first program expands the magnetic field in plane waves $\bm k+\bm G$ with two transverse polarizations~\cite{ho1990existence}. In
$\nabla\times\epsilon^{-1}\nabla\times\bm H=(\omega/c_0)^2\bm H$ the inverse permittivity acts on the displacement field, whose
normal component is continuous at the surface while its tangential components are not. We therefore use the matrix of
$1/\epsilon$ for the component normal to the surface and the inverse of the matrix of $\epsilon$ for the tangential
components, as was done for two-dimensional crystals in Ref.~\cite{david2006fast}. The field of normals is obtained from $\nabla L$. The same number of plane
waves is used for all Bloch vectors, the integer nearest to $(N/2)(k_{\rm c}/k_n)^3$ for the cut-off $k_{\rm c}$: $544$, $827$ and $1195$ waves for
$N=136$ and $832$, $1265$ and $1828$ for $N=208$ at $k_{\rm c}/k_n=2.0$, $2.3$ and $2.6$. This program is used for the search, for
the search of the zone, for the densities of states and bands in Fig.~1 of the Letter and in Sec.~\ref{sec:poly} ($k_{\rm c}=2.3k_n$) and for the covering
of Sec.~\ref{sec:cover}. At these cut-offs the modes next to the gap lie too high, both edges by nearly the
same amount. The shift is between $0.4$ and $0.5\%$ in frequency for Fig.~1(b), where the shaded gap is $0.30\%$ wide, and between $0.4$ and $0.9\%$ in energy at $2.6k_n$ (compare Tables~\ref{tab:cover} and \ref{tab:grid}). The density of states in Fig.~1(b) was calculated from $6000$ randomly chosen Bloch vectors and divided by that of a uniform medium with the same number of states below the gap. The points $\mathrm{N}$ and $\mathrm{N}'$ of the path lie at $(\tfrac12,\pm\tfrac12,0)\,2\pi/a$.

\subsection{Real-space grid}
The second program represents the magnetic field on a grid of $M^3$ points in the primitive cell. The curl is calculated in Fourier space, and the $N+16$ lowest
states are found by a preconditioned block iteration in double precision~\cite{johnson2001block}. Every voxel has an inverse
permittivity tensor~\cite{kottke2008perturbation}. For the direction normal to the surface it contains the average of $1/\epsilon$ over the voxel, for the two tangential directions the inverse of the
average of $\epsilon$. The volume fraction of the solid in a voxel is determined from $4^3$
points, which count as solid if $L>0$ and if they lie outside the channels. The normal is taken from $\nabla L$. This is also done at the surfaces of the channels, where it is an approximation.

The extrema of the bands on a grid do not lie exactly at the Bloch vectors found with plane waves. We therefore followed them
on every grid. At a Bloch vector $\bm k_1$ all $N+16$ states are calculated. The operator at $\bm k_1+\bm d$ is a quadratic
polynomial in $\bm d$ and is evaluated between these states without approximation; the extremum of the band in the small
matrix within a small ball gives the next Bloch vector, where the full problem is solved. A step counts only if
the mode found in the full solution is higher (band $N$) or lower (band $N+1$) than before. The starting points were all Bloch
vectors at which the plane-wave program had found a mode close to one of the edges.

\begin{table*}
\caption{\label{tab:grid}Gaps on grids of $M^3$ points per primitive cell with the extrema of the bands followed on each
grid. For the limit every extremum is extrapolated separately in $1/M^2$ from the two finest grids of the row, for silica from four finer grids (see text). Energies are given in units of $(c_0k_n)^2$. A
negative value means that the bands overlap. The last four rows are the crystals of the first series of Sec.~\ref{sec:search}, continued from the crystal with 3349 pairs.}
\begin{ruledtabular}
\begin{tabular}{lccccccccc}
 & & \multicolumn{4}{c}{Gap in energy (\%)} & \multicolumn{2}{c}{Edges, limit} & \multicolumn{1}{c}{Gap in frequency} \\
Crystal & $N$ & $M=64$ & 80 & 96 & limit & $E_N$ & $E_{N+1}$ & limit (\%) \\ \hline
Index 1.52 & 136 & 1.598 & 1.624 & 1.638 & 1.671 & 0.67060 & 0.68190 & 0.836 \\
Silica, 1.444 & 208 & 0.624 & 0.673 & 0.702 & 0.750 & 0.70959 & 0.71494 & 0.375 \\
Index 1.4142 & 208 & 0.094 & 0.125 & 0.142 & 0.181 & 0.72172 & 0.72303 & 0.091 \\
Index 1.40 & 208 & $-0.015$ & 0.030 & 0.051 & 0.097 & 0.72695 & 0.72766 & 0.049 \\
Index 1.40 with channels & 208 & $-0.017$ & 0.027 & -- & 0.088 & 0.72724 & 0.72788 & 0.044 \\
Index 1.60 & 136 & 2.902 & 2.935 & 2.954 & 2.997 & 0.62357 & 0.64254 & 1.499 \\
Index 1.70 & 136 & 4.358 & 4.379 & 4.393 & 4.424 & 0.58101 & 0.60729 & 2.212 \\
Index 2.00 & 136 & 9.441 & 9.492 & 9.523 & 9.589 & 0.47556 & 0.52346 & 4.797 \\
Silica, 3349 pairs, continued & 208 & 0.518 & 0.558 & 0.578 & 0.620 & 0.70606 & 0.71045 & 0.310 \\
Silica, 6443 pairs, continued & 208 & 0.516 & 0.558 & 0.574 & 0.611 & 0.70558 & 0.70990 & 0.306 \\
Silica, 11\,271 pairs, continued & 208 & 0.489 & 0.526 & 0.547 & 0.596 & 0.70603 & 0.71025 & 0.298 \\
Silica, 17\,764 pairs, continued & 208 & 0.483 & 0.522 & 0.542 & 0.586 & 0.70588 & 0.71003 & 0.293 \\
\end{tabular}
\end{ruledtabular}
\end{table*}

The gaps are listed in Table~\ref{tab:grid}. Every extremum was extrapolated separately in $1/M^2$, and the edges in the limit are the highest
and the lowest of the extrapolated values; the gap in the limit can therefore be smaller than an extrapolation of the gaps in the table. For the indices $1.52$ and $1.4142$ the
limits from the pairs $(64,80)$ and $(80,96)$ differ by at most $0.003$ percentage points in energy, for index $1.40$ by $0.013$ percentage points. At $1.40$
the bands overlap on the coarsest grid and the gap exists only on the two finer grids and in the limit. For silica we also calculated the levels at 28 Bloch vectors, those of the extrema closest to the edges, on finer grids with $M=112$, $128$, $144$ and $176$. The width at these Bloch vectors is $0.366\%$ of the frequency for $M=128$, $0.369\%$ for $M=144$ and $0.372\%$ for $M=176$, and the limit from the four grids is $0.375\%$, the value quoted in the Letter. Following the extrema on the grids with $M=80$ and $96$ alone gives $0.381\%$. In the limit several maxima of
band 208 agree within $10^{-5}$ in energy, among them those at $\bm k=(0.400,0.348,0.684)\,2\pi/a$ and $(0.312,0.074,-0.572)\,2\pi/a$. The minimum of band 209 lies at $(0.141,0.129,0.221)\,2\pi/a$, and on the calculated grids near H, $\bm k=(1,0,0)\,2\pi/a$. For index $1.52$ the maximum of band 136 is at
$(0.126,0.506,0.002)\,2\pi/a$ and the minimum of band 137 near $\Gamma$. For index $1.40$ the maximum of band 208 is at $\Gamma$. The
gaps of about $6.6\%$ and $8.8\%$ of the frequency for $N=136$ at the indices $2.2$ and $2.5$ were calculated at fixed Bloch vectors, without following the extrema on each grid, and are therefore approximate; at $2.2$ following them on the grids with $M=64$ and $80$ gives about $6.5\%$.

\section{Separate check}\label{sec:check}
For the crystals of index $1.52$ and $1.40$ the gaps were calculated a second time with two independently written programs, starting from
the lists of coefficients. One of them diagonalizes dense matrices of 500 to 3000 plane waves.
The other uses a grid of $48$, $64$ or $96$ points per primitive lattice vector and an averaged tensor in each voxel. With plane waves the zone was
searched by direct solution at $1807$ (index $1.52$) and $690$ Bloch vectors (index $1.40$) and by an effective
matrix model at $2.9\times10^5$ to $4.3\times10^5$ further ones. The 11 to 16 most critical extrema of each edge were refined
and the best four of each edge calculated on the finest grids. Table~\ref{tab:check} shows the result. The energies of the edges are higher than ours by
$0.02$ to $0.10\%$. For both crystals the minimum of the upper band that determines our value, near $\Gamma$ for index $1.52$ and at $(0.93,0.91,0.85)\,2\pi/a$ for index $1.40$, was not among the
extrema followed in this check. Our calculation includes it, which contributes to our slightly smaller values.

For the silica crystal the first of these programs was used at the 28 Bloch vectors of Sec.~\ref{sec:bands}. With $1350$, $2100$ and $3000$ plane waves the width between bands 208 and 209 is $0.61$, $0.66$ and $0.70\%$ in energy. It increases with the number of waves toward the limit of Table~\ref{tab:grid}. With $3000$ waves the edges lie at $0.71080$ and $0.71582$, above those in the table by $0.17$ and $0.12\%$.

\begin{table}
\caption{\label{tab:check}Separate check with two other programs. Energies in units of $(c_0k_n)^2$. The numerical error of the modes at a given Bloch vector is estimated as $0.0003$ in energy, that of the gaps as
$0.03$ percentage points in energy and $0.02$ in frequency.}
\begin{ruledtabular}
\begin{tabular}{lcccc}
 & $E_N$ & $E_{N+1}$ & \multicolumn{2}{c}{Gap (\%)} \\
 & & & energy & frequency \\ \hline
Index 1.52 & 0.6708 & 0.6826 & 1.73 & 0.87 \\
Index 1.40 & 0.7271 & 0.7279 & 0.11 & 0.06 \\
\end{tabular}
\end{ruledtabular}
\end{table}

\section{Modes in the time domain}\label{sec:time}
As a test of the discretization we calculated modes with the finite-difference time-domain program
TorchFDTD~\cite{torchfdtd}, version 1.8.0. One cubic cell with Bloch phases on its faces was divided into $72^3$, $112^3$ and
$144^3$ cells with an averaged inverse permittivity tensor, the field was excited by random dipoles and recorded at random points,
and the frequencies were obtained from the signals by a matrix pencil. The cubic cell holds two primitive cells. Every dipole was therefore repeated at the centering translation with the phase that belongs to the Bloch vector, so that only the states of the primitive cell at this Bloch vector are excited. The results were extrapolated in the square of the grid step. For the indices $1.52$, $1.4142$ and $1.40$
we chose the Bloch vectors that determined the two edges in an earlier stage of the search, for silica one Bloch vector of each edge from the final crystal. Table~\ref{tab:time} compares
the modes with those of the grid program at the same Bloch vectors. They agree within $1.3\times10^{-4}$ in $E$. This confirms the
modes at given Bloch vectors; the search of the zone is tested in Sec.~\ref{sec:cover}. For the other crystals the Bloch vectors differ from the final ones; for index $1.40$ the point $\Gamma$, where the maximum
of band 208 lies, was not among them. For the upper edge of silica, close to H, the number of the band was taken from the grid
program.

\begin{table}
\caption{\label{tab:time}Modes $N$ and $N+1$ at selected Bloch vectors, in units of $(c_0k_n)^2$, from the time domain and from
the grid program, both extrapolated.}
\begin{ruledtabular}
\begin{tabular}{lcccc}
 & \multicolumn{2}{c}{Time domain} & \multicolumn{2}{c}{Grid program} \\
 & $E_N$ & $E_{N+1}$ & $E_N$ & $E_{N+1}$ \\ \hline
Index 1.52 & 0.67055 & 0.68193 & 0.67060 & 0.68198 \\
Silica, 1.444 & 0.70957 & 0.71488 & 0.70958 & 0.71501 \\
Index 1.4142 & 0.72168 & 0.72304 & 0.72170 & 0.72303 \\
Index 1.40 & 0.72672 & 0.72762 & 0.72678 & 0.72766 \\
\end{tabular}
\end{ruledtabular}
\end{table}

\section{Covering of the Brillouin zone}\label{sec:cover}
A search with random points and ascents can miss a narrow extremum. The following test, which like that of Ref.~\cite{itin2026packing} covers the zone with cubes, shows for the plane-wave model
that one selected frequency in the gap is not reached by a mode at any Bloch vector. An extremum that has been missed can then not close the gap of this model. We use units with $c_0=k_n=1$. The frequencies $\omega$ are the positive eigenvalues of
\begin{equation}
D(\bm k)=\begin{pmatrix}0&A^\dagger\\A&0\end{pmatrix},\qquad A=\Upsilon^{1/2}\,i(\bm k+\bm G)\times,
\end{equation}
where $\Upsilon$ is the matrix of the inverse permittivity and $A$ acts on magnetic fields with three components for each plane wave. Longitudinal fields have the eigenvalue zero and do not disturb. $D(\bm k+\bm q)-D(\bm k)$ is linear in $\bm q$ and its norm is not larger
than $\Lambda|\bm q|$ with $\Lambda=\|\Upsilon\|^{1/2}$. $\Lambda$ is thus the upper limit for the slope of the bands (group velocity) mentioned in the Letter. For $\|\Upsilon\|$ we take the largest eigenvalue found with 120 Lanczos steps with full orthogonalization plus the norm of its residual, and $\Lambda$ is then enlarged by a factor of $1.002$. The question is whether a
frequency $\omega_0$ in the gap is an eigenvalue of $D$ anywhere in the zone.

\emph{Modes at the center of a cube.} We divide the zone into cubes. At the center $\bm k$ of a cube we calculate the $m/2$ states with frequencies $\omega_j$
closest to $\omega_0$ on either side of it ($m=116$ for $N=136$ and 160 for $N=208$), as orthonormal vectors in which $D$ is diagonal, and the matrices $V_i$ of $\partial D/\partial k_i$ between them. Let $r$ be an upper limit for the spectral norm of the matrix of their residuals.
We choose a window $(\omega_0-\Delta,\omega_0+\Delta)$, where $\Delta$ lies in the middle of the widest spacing between the largest of the distances $|\omega_j-\omega_0|$. The inertia of the matrix of $A^\dagger A-(\omega_0\pm\Delta)^2$ between the transverse plane waves gives the number of modes below each end of the window.
The difference of the two numbers was always equal to the number of calculated modes in the window, so that none is missed there. The number for the lower end plus the number of calculated modes between $\omega_0-\Delta$ and $\omega_0$ was always $N$.

\emph{Modes in the cube.} Let $P$ be the space of the $m$ states and $Q$ its complement. The matrix that consists of the blocks $D_{PP}$ and $D_{QQ}$ alone differs from $D(\bm k)$ by at most $r$, and so do its eigenvalues. Where the calculated modes in the window are farther than $r$ from its ends,
$D_{QQ}$ has no eigenvalue within $\Delta-r$ of $\omega_0$, since $D(\bm k)$ has no others there. In part of the cubes their distance $h$ from the ends is smaller than $r$. The inertia then gives the bound $\Delta-r^2/h$, which in the cubes we examined differs from $\Delta-r$ by at most $3\%$ of $\Delta$; the program used $\Delta-r$ throughout. At $\bm k+\bm q$ we set $e=\Lambda|\bm q|+r$. The coupling between $P$ and $Q$ is then at
most $e$, and $D_{QQ}-\omega_0$ has no eigenvalue of modulus below $\Delta-e$. For $e<\Delta$, if $\omega_0$ were an eigenvalue of $D(\bm k+\bm q)$, the
Schur complement
\begin{equation}
D_{PP}-\omega_0-D_{PQ}(D_{QQ}-\omega_0)^{-1}D_{QP}
\end{equation}
would be singular. This is impossible if all eigenvalues of the $m\times m$ matrix
${\rm diag}(\omega_j)+\bm q\cdot\bm V-\omega_0$ have a modulus larger than $e^2/(\Delta-e)$. To check this for all $\bm q$ of the cube, the cube is
divided into smaller cubes. If $s$ is half the diagonal of a small cube, the eigenvalues of the matrix differ within it from those at its center by at most $s$ times the square root of the largest eigenvalue of $\sum_iV_i^2$ (or $s\Lambda$, if this is smaller), and for $e$ we take the value at the point of the small cube that is farthest from $\bm k$.
An allowance of $2\times10^{-5}$ in $\omega$ for rounding is added to the modulus that is required. The small cubes are
refined until the condition is satisfied everywhere. A cube for which this fails is cut into eight cubes with new centers.

\begin{table*}
\caption{\label{tab:cover}Covering of the Brillouin zone at the cut-off $2.6k_n$. $E_0=[\omega_0/(c_0k_n)]^2$ is the energy that is excluded,
$E_<$ and $E_>$ are the highest mode below and the lowest mode above $E_0$ at the centers of the cubes. The number of cubes tested includes those that were subdivided further.}
\begin{ruledtabular}
\begin{tabular}{lcccc}
 & Index 1.52 & Silica, 1.444 & Index 1.4142 & Index 1.40 \\ \hline
Plane waves & 1195 & 1828 & 1828 & 1828 \\
$E_0$ & 0.6825 & 0.71624 & 0.72594 & 0.73036 \\
Cubes with full solution at the center & 11\,440 & 11\,440 & 55\,115 & 74\,697 \\
Side of the smallest of them in $2\pi/a$ & 1/32 & 1/32 & 1/128 & 1/128 \\
Smaller cubes tested for the condition, in millions & 0.339 & 2.343 & 28.62 & 43.54 \\
$E_<$ & 0.67552 & 0.71395 & 0.72538 & 0.72991 \\
$E_>$ & 0.68797 & 0.71860 & 0.72660 & 0.73081 \\
\end{tabular}
\end{ruledtabular}
\end{table*}

\emph{The region.} In units of $2\pi/a$ the cubes $0\le k_i\le1$ and $-1\le k_i\le0$ together contain every Bloch vector of the bcc lattice up to a reciprocal lattice vector. The second follows from the first by time reversal, and the threefold axis permutes the components, so that
the part of the first cube in which $k_x$ is the largest component is sufficient. It has one sixth of the volume of the zone. The 1195 or 1828 plane waves are those for which $|\bm k_{\rm m}+\bm G|$ is smallest at the center $\bm k_{\rm m}=(\frac12,\frac12,\frac12)2\pi/a$ of the first cube, with a part of the last shell of equal $|\bm k_{\rm m}+\bm G|$ (35 of 60 and 4 of 96 waves). They are the same for all Bloch vectors in the region of the calculation.
For the other parts of the zone the set is transformed in the same way as the Bloch vector. The region is contained in 11\,440 cubes of side $(2\pi/a)/32$, which were sufficient
for the two wider gaps. For the indices $1.4142$ and $1.40$ a part of them had to be divided down to a side of $(2\pi/a)/128$ (Table~\ref{tab:cover}). In all four
cases the condition is satisfied in all cubes. In the discretized
problem there is hence a frequency in the gap that is not reached by a mode at any Bloch vector.

This result refers to the plane-wave model at the cut-off $2.6k_n$, whose modes next to the gap are $0.4$ to $0.9\%$ too high in energy, $0.2$ to $0.4\%$ in frequency, and it
does not include the error of the discretization, which is treated in Sec.~\ref{sec:bands}. The energy $E_0$ lies in the gap of this model and not in the gap in the limit of an infinitely fine grid: it is above the upper edge of the latter by $0.04\%$ (index $1.52$), $0.09\%$ (silica) and $0.19\%$ (index $1.40$) of the frequency. The test is numerical: $\Lambda$ is a computed value, and the calculation was done with floating-point numbers, partly in single
precision with the allowance given above, not with interval arithmetic.

\section{Bragg planes}\label{sec:bragg}
\begin{figure}[t]
\includegraphics[width=\columnwidth]{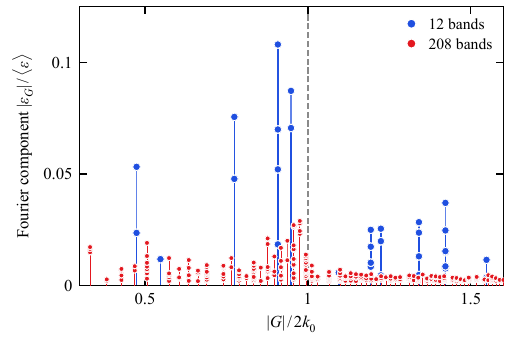}
\caption{\label{fig:peaks}Fourier components of the permittivity versus the length $|\bm G|$ of the reciprocal lattice vector for the crystals with $N=12$ (fcc, index $1.80$) and $N=208$ (bcc, index $1.444$). Components with $|\epsilon_{\bm G}|/\eb<0.002$ and those outside the range of the axis are omitted. Dashed line, Bragg condition $|\bm G|=2k_0$.}
\end{figure}
Figure~\ref{fig:peaks} shows $|\epsilon_{\bm G}|/\eb$ for the fcc crystal with $N=12$ at index $1.80$ and the silica crystal with $N=208$. The directions of the components with $|\bm G|\le2k_0(1+D)$ at index $1.444$ are shown in Fig.~1(c) of the Letter. The contrast is $c=0.37$ in both structures at this index. With
$p_{\bm G}=|\epsilon_{\bm G}|^2$ the effective number of gratings of equal strength (each pair $\pm\bm G$, i.e., each pair of Bragg planes, is one grating of the Letter) is
\begin{equation}
N_{\rm eff}=\Big(\sum p_{\bm G}\Big)^2\Big/\sum p_{\bm G}^2,
\label{eq:neff}
\end{equation}
where the sums run over the pairs $\pm\bm G$ with $0.85<|\bm G|/2k_0<1.05$. For the silica crystal the shell contains 214 pairs with $43\%$ of $c^2$, and $N_{\rm eff}=67$; for $N=12$ it contains 16 pairs
with $47\%$ of $c^2$, and $N_{\rm eff}=10$. The largest $|\epsilon_{\bm G}|/\eb$ is $0.029$ ($0.078c$) for silica and $0.109$ ($0.18c$) for $N=12$. The other crystals are listed in Table~\ref{tab:fam}.

Equation~(2) of the Letter uses the overlap $D=2(R_N-1)/(R_N+1)$ with the ratio $R_N$ of Sec.~\ref{sec:search}. The largest contrast, $c=(n-1/n)/2$, is reached when the solid fills the fraction $1/(1+n^2)$ of the volume. When a sum of many waves is cut at half filling to give two materials, these waves keep the share $2/\pi$ of $c^2$~\cite{maiwald2019limits}. In the crystals of Table~\ref{tab:fam} the components with $|\bm G|\le(1+D)\,2k_0$ hold $63$ to $68\%$.
The stop band of a vector $\bm G$ is centered within the overlap for light that travels at an angle $\theta$ to $\bm G$ with $1-D/2<|\bm G|/(2k_0\cos\theta)<1+D/2$. For $|\bm G|=(1-D/2)\,2k_0$ these directions fill a cone of half angle $\sqrt{2D}$, which is the fraction $D/2$ of all directions. If each wave is coupled to several others by vectors $\bm G_i$ and all these waves are coupled in the same way, the mean square of the relative frequency shifts is $\sum_i(|\epsilon_{\bm G_i}|/2\eb)^2$, so that the stop band has the width $(\sum_i|\epsilon_{\bm G_i}|^2)^{1/2}/\eb$ when all frequencies shift by the same amount.
The estimate neglects the variation of the width with direction, which in the silica crystal is larger than the gap itself. Four further effects are left out. For shorter $\bm G$ the directions form a ring around $\bm G$ and make up the smaller fraction $(D/2)|\bm G|/2k_0$, and the coupling depends on the polarization. Each of these two effects lowers the first term by about $10$ to $15\%$. Where three equal gratings meet, they open a stop band $\sqrt3$ times as wide as that of one~\cite{maiwald2019limits}, which raises the first term by a factor of about $1.24$ for a hexagonal pattern. These three effects partly cancel. The coupling to waves farther from the Bragg condition shifts the band edges by an amount that scales as $c^2$~\cite{itin2026packing}. At $D=c^2/\pi$, where the estimated gap closes, both terms of Eq.~(2) are of the order $c^2$ as well, so that the estimate does not become exact in the limit of small contrast.

The width vanishes at the index $\sqrt{1+\pi D}+\sqrt{\pi D}$, listed as $n_2$ in Table~\ref{tab:fam}. The contrast $(n-1/n)/2$ at $n_{\rm c}$ differs from that at this index by $7\%$ on average and by at most $20\%$ (bcc, $N=12$). For $N=136$ the widths from Eq.~(2) are $0.2$ to $0.6$ percentage points below the calculated ones between the indices $1.45$ and $2.5$, and for $N=208$ they agree within $0.13$ percentage points between $1.3835$ and $1.444$. For silica the estimate changes from $0.38$ to $0.28\%$ if the volume fraction of the crystal and the share $0.62$ that belongs to it are used. A change of the first term by $1\%$ shifts this width by $0.04$ percentage points. At the lowest indices of the crystals with $N=208$, $416$ and $832$ ($1.3835$, $1.3388$ and $1.3230$) Eq.~(2) gives $-0.12$, $-0.36$ and $-0.21\%$, where the calculated gaps are open but narrower than $0.01\%$. For silica it gives $0.48$ and $0.69\%$ for $N=416$ and $832$, compared with the calculated $0.52\%$ for both.

For $N=2$ only the four gratings of type $\{111\}$ act, so that an average over many gratings does not apply, and Eq.~(2) would close the gap at the index $2.23$. Cut at half filling, their sum with the phases of the diamond structure keeps the share $0.74$ of $c^2$, and each component has $|\epsilon_{\bm G}|/\eb=0.305c$. In the homogeneous medium band 2 has its maximum at the point W of the Brillouin zone and band 3 its minimum at L. At L two waves are coupled, and the edge rises by the fraction $|\epsilon_{\bm G}|/2\eb$. At W four waves are coupled, and the edge falls by $|\epsilon_{\bm G}|/\sqrt2\eb$. With $D=25.4\%$ the width is $0.368c-0.254$.

For the crystals with $N=328$, $424$ and $444$ in Table~\ref{tab:largeN}, Eq.~(2) gives $0.8\%$. They were searched in far fewer steps than the crystals with $N=208$ and with components only up to $1.06\times2k_n$. Their gaps may therefore become wider in longer searches. The contrast at which the gaps with $N=294$, $328$ and $576$ of Sec.~\ref{sec:search} close is $9$ to $20\%$ higher than estimated.

In the crystal of index $1.52$ the 15 pairs of Itin's starting set~\cite{itin2026packing}, whose directions are close to the vertices of an icosidodecahedron, are among the strongest although the search began with random coefficients.
They have $|\bm G|/2k_0=0.933$ ($\{600\}$) and $0.959$ ($\{532\}$), the ranks 1 to 9, 13 to 15 and 19 to 21 among the 153 pairs in the shell, and $37\%$ of the $c^2$ in the shell. The pairs between them
are of type $\{620\}$. For $N=208$ the same vectors have only $0.81$ and $0.83$ of the length $2k_0$. The strongest planes of the crystals with $N=208$ belong to $\{640\}$, $\{701\}$, $\{543\}$ and $\{550\}$.

\section{Transmission of slabs}\label{sec:slab}
The slabs of Fig.~4(a) of the Letter (silica) and of Fig.~\ref{fig:poly}(c) (index $1.52$) consist of $5\times5$ and $10\times10$ cubic cells in the plane, respectively, with periodic boundary conditions, and of $10$, $20$ or $30$ cells in the
direction $[001]$. There is air on both sides, and absorbing layers end the volume. The calculations were made with TorchFDTD~\cite{torchfdtd}, version
1.8.0, with $64$ (silica) and $32$ (index $1.52$) grid cells per $a$. Because of the finite lateral size the two components of all in-plane wave vectors are multiples of $2\pi/(5a)$ or $2\pi/(10a)$; the waves
belong to $25$ or $100$ in-plane Bloch vectors. A sheet of currents in front of the slab radiates the plane waves with all in-plane wave vectors for which the angle of incidence $\theta$ fulfills $\sin\theta<0.98$ at the frequency $\omega_{\rm r}$ defined in Table~\ref{tab:slab}, in both polarizations, with equal power and
random phases. These are $4154$ waves for index $1.52$ and $1450$ for silica. The flux behind the slab is decomposed into plane waves, and the transmission of a Bloch vector
is the flux of all its waves divided by that in a run without the slab. It belongs to one superposition of about $42$ or $58$ incident waves with random phases and is not the largest transmittance of a single incident
wave. The runs were $2000$ periods $2\pi/\omega_{\rm r}$ long for index $1.52$ and $3000$ periods for silica, and the frequencies were sampled in steps of $2.5\times10^{-4}\omega_{\rm r}$. The run without the slab lasted $120$ periods. Before the Fourier transformation the fields are multiplied by a Gaussian $\exp[-(t-t_0)^2/2w^2]$ with $t_0=45$ and $w=434$ ($657$ for silica) periods, which limits the resolution to about $0.1\%$ ($0.07\%$). At the end of the runs the field had not
left the thicker slabs completely. During the last $5\%$ of a run the field behind the slab still reached $2$, $21$ and $29\%$ of its largest value for $10$, $20$ and $30$ cells of index $1.52$, and $1$, $9$ and $24\%$ for silica. Narrow resonances outside the gap therefore appear broadened, and
the transmission outside the gap falls with the thickness of the slab, which apart from interference fringes it would not do in a stationary calculation without absorption.

\begin{table*}
\caption{\label{tab:slab}Transmission of slabs. $\omega_{\rm r}$ is a reference frequency close to the center of the gap in the limit of an infinitely fine grid, $[\omega_{\rm r}/(c_0k_n)]^2=0.67620$ for index $1.52$ and $0.71226$ for silica, and $\lambda$ the vacuum wavelength there. ``Largest transmittance'' is the largest value among the in-plane Bloch vectors, $100$ for index $1.52$ and $25$ for silica;
its minimum is that over the sampled frequencies inside the gap of the grid. The values for all waves together are those at the frequency inside the gap at which the largest transmittance of the slab of 30 cells is smallest. The decay lengths of the amplitude, from 10 to 20 and from 20 to 30 cells, are calculated from the largest transmittances at this frequency and at the sampled frequency next to the center of the gap; for index $1.52$ and $10$ cells the value at the former frequency is $6.5\times10^{-4}$, and for silica the two frequencies are the same. They are given in units of the vacuum wavelength at the frequency concerned.}
\begin{ruledtabular}
\begin{tabular}{lcccccc}
 & \multicolumn{3}{c}{Index 1.52} & \multicolumn{3}{c}{Silica, 1.444} \\
Cells & 10 & 20 & 30 & 10 & 20 & 30 \\ \hline
Thickness$/\lambda$ & 26.2 & 52.5 & 78.7 & 31.0 & 62.0 & 93.1 \\
Largest transmittance, minimum in the gap & $5.5\times10^{-4}$ & $4.6\times10^{-7}$ & $5.2\times10^{-10}$ & $3.1\times10^{-3}$ & $1.2\times10^{-5}$ & $1.2\times10^{-7}$ \\
Largest transmittance, center of the gap & $5.6\times10^{-4}$ & $6.4\times10^{-7}$ & $1.8\times10^{-9}$ & $3.2\times10^{-3}$ & $1.2\times10^{-5}$ & $1.2\times10^{-7}$ \\
All waves together & $2.4\times10^{-4}$ & $7.6\times10^{-8}$ & $5.4\times10^{-11}$ & $1.7\times10^{-3}$ & $4.4\times10^{-6}$ & $2.2\times10^{-8}$ \\
Largest transmittance, $0.988\,\omega_{\rm r}$ & 0.23 & 0.15 & 0.11 & 0.25 & 0.17 & 0.13 \\
Largest transmittance, $1.012\,\omega_{\rm r}$ & 0.16 & 0.08 & 0.04 & 0.27 & 0.19 & 0.13 \\ \hline
Gap on this grid, $\omega/\omega_{\rm r}$ & \multicolumn{3}{c}{1.0004 to 1.0061 ($0.56\%$)} & \multicolumn{3}{c}{0.9996 to 1.0023 ($0.27\%$)} \\
Decay length$/\lambda$, at the minimum & \multicolumn{3}{c}{7.2 and 7.8} & \multicolumn{3}{c}{11.1 and 13.4} \\
Decay length$/\lambda$, center of the gap & \multicolumn{3}{c}{7.8 and 9.0} & \multicolumn{3}{c}{11.1 and 13.4} \\
\end{tabular}
\end{ruledtabular}
\end{table*}

The numbers are listed in Table~\ref{tab:slab}. On these grids the gaps are narrower than in the limit and shifted. In the figures the frequency is divided by
the center of the gap on the grid. For silica the gap on the grid was determined from the modes at eight Bloch vectors at which the bands next to the gap have their extrema, calculated in the time domain as in Sec.~\ref{sec:time} with the discretization used for the slabs. With $48$, $56$ and $64$ grid cells per $a$ it is $0.20$, $0.24$ and $0.27\%$ wide. Both edges change
approximately in proportion to the square of the grid spacing, and extrapolated to zero spacing the width is $0.36\%$. Eleven of the sampled frequencies lie in the gap of the grid with $64$ cells per $a$. On the grids with $48$ and $56$ cells per $a$ the largest transmittance behind $30$ cells at the center of the gap is $2.4\times10^{-7}$ and $1.5\times10^{-7}$. A slab of four cells of a crystal of index $1.61$ was calculated before by Itin~\cite{itin2026packing}.

To see the effect of errors that differ from cell to cell, the surface of the slab of $20$ cells with index $1.52$ was displaced by a smooth random vector field with a Gaussian
correlation length of $0.1a$. With an rms displacement per component of $0$, $0.5$, $1.0$ and $1.5\%$ of $a$ the lowest transmission of all waves together in the gap is $7.2\times10^{-8}$,
$1.3\times10^{-7}$, $1.2\times10^{-6}$ and $3.6\times10^{-4}$. One realization was calculated for each value.

For Figs.~4(b) and 4(c) of the Letter a sheet of currents $14\lambda$ in front of a silica slab of $16$ cells radiates a beam at $35^\circ$ to the normal, polarized perpendicular to the plane of incidence. Its field has a Gaussian profile that falls to $1/e$ at a distance of $3.5\lambda$ from the axis. The beam is uniform in the
direction perpendicular to the plane of incidence, in which the volume is one cell wide. In the plane of incidence it is $14$ cells ($43\lambda$) wide, of which the figure shows $21\lambda$. Both lateral boundary conditions are periodic, so that light leaving on one side enters again on the other. The grid is that of the other silica slabs. The run lasted $3000$ periods, and with $t_0=45$ and $w=657$ periods the resolution is about $0.07\%$. At the end the
field behind the slab still reached $2\%$ of its largest value. The figure shows $|\bm E|^2$ at $0.9840$ and $1.0010\,\omega_{\rm r}$, divided for each frequency by the value that $99.5\%$ of the points in front of the slab do not exceed. The mean of $|\bm E|^2$ between $1\lambda$ and $3\lambda$ behind the slab, divided by the mean at more than $1\lambda$ in front of it, where incident and reflected light overlap, is $6.3\times10^{-2}$ and $9.7\times10^{-6}$. The section illustrates the decay for one direction of
incidence.

\section{Tolerances}\label{sec:tol}
The gap of an imperfect crystal was calculated with the plane-wave program, with a search of the whole zone for each case, for three kinds of errors. (i) The whole crystal shrinks or is stretched uniaxially along $[001]$, $[110]$ or $[111]$. (ii) The surface is displaced by a smooth random vector field that is the same in every primitive
cell, with a Gaussian correlation length of $0.1a$, at constant volume of the solid. (iii) The shape is blurred by the volume element of the writing process. For this the structure was convolved
with a Gaussian that is longer along $[001]$ than across it, and the new surface was put at the threshold that leaves the volume of the solid unchanged.
Table~\ref{tab:tol} lists the values at which the gap closes; in case (iii) the width of the Gaussian across $[001]$ was fixed and its length varied. Case (ii) is unfavorable, because the same error in all cells changes the Fourier components on which the gap depends;
errors that differ from cell to cell were studied in the preceding section.
Case (iii) is a systematic error, which can be reduced by a correction of the written shape; the values given are for the uncorrected shape.

In these three cases the error is the same in the whole crystal or its mean is zero. If the mean position of the surface drifts slowly through the sample, for instance because of the exposure or of nonuniform shrinkage, the gap itself is shifted,
and two parts of the sample have no common gap if the shift exceeds the width of the gap. The area of the surface per volume is $12.5/a$ for index $1.52$ and $14.9/a$ for silica.
The relative change of the frequency of the gap with the volume fraction of the solid is $-0.44$ and $-0.38$, for the calculated bands as well as for the homogeneous medium of permittivity $\eb$, where it is $-(n^2-1)/2\eb$.
The gap is therefore shifted by its own width if the whole surface is displaced by $0.153\%$ of $a$ for index $1.52$ and by $0.066\%$ of $a$ for silica. At $\lambda=1.55$ $\mu$m these are $6.2$ and $3.2$ nm; for index $1.52$ and $\lambda=3$ mm it is 12 $\mu$m.
The same shift results from a change of the refractive index of the solid by $0.02$ and $0.01$.

For the silica crystal with $N=416$ (Sec.~\ref{sec:double}) the surface per volume is $14.8/a$, and the passages through the solid and the air are $0.067a$ and $0.095a$ wide. The share of the solid thinner than $0.05a$ is $5\%$ and that thinner than $0.03a$ is $0.4\%$, compared with $6$ and $1\%$ for $N=208$. With $\eb=1.437$ and the gap of $0.52\%$ the same estimate gives a displacement of the whole surface by $0.093\%$ of $a$, i.e., $4.4$ nm at $\lambda=1.55$ $\mu$m, where $a=4.78$ $\mu$m.

\emph{Absorption and dispersion.} Absorption in the solid broadens a mode, relative to its frequency, by at most the loss tangent of the solid. A gap remains visible if the loss tangent is much smaller than its relative width, i.e., than $4\times10^{-3}$ for the silica crystal of the Letter and than $6\times10^{-5}$ for the narrowest gaps of Sec.~\ref{sec:double}. The attenuation of optical fibers at $\lambda=1.55$ $\mu$m, $0.2$ dB/km, corresponds to a loss tangent of about $10^{-11}$. The index of silica changes there by $-0.012$ per $\mu$m~\cite{malitson1965interspecimen}, i.e., by about $10^{-4}$ across the gap. By the estimate above this changes the width of the gap by about $1\%$ of itself.

\begin{table}
\caption{\label{tab:tol}Deviations at which the gap closes. The displacements are rms values per component. In the rows on displacements and writing volume the lengths in parentheses are for a gap at $\lambda=1.55$ $\mu$m.}
\begin{ruledtabular}
\begin{tabular}{lcc}
 & Index 1.52 & Silica, 1.444 \\ \hline
Shrinkage (stretching) in \% & & \\
\quad along $[001]$ & 2.44 (1.98) & 0.79 (0.66) \\
\quad along $[110]$ & 2.03 (1.98) & 0.79 (0.59) \\
\quad along $[111]$ & 2.23 (1.47) & 0.82 (0.84) \\
Same displacement in all & & \\
cells in \% of $a$ & & \\
\quad five realizations & 0.92 to 1.20 & 0.45 to 0.50 \\
\quad mean & 1.04 (42 nm) & 0.48 (23 nm) \\
Writing volume, FWHM & & \\
in \% of $a$ & & \\
\quad across $[001]$, fixed & 3 (0.12 $\mu$m) & 2 (0.10 $\mu$m) \\
\quad along $[001]$ & 9.2 (0.38 $\mu$m) & 6.4 (0.31 $\mu$m) \\
\end{tabular}
\end{ruledtabular}
\end{table}

\section{A crystal for polymers}\label{sec:poly}
\begin{figure*}
\includegraphics[width=\textwidth]{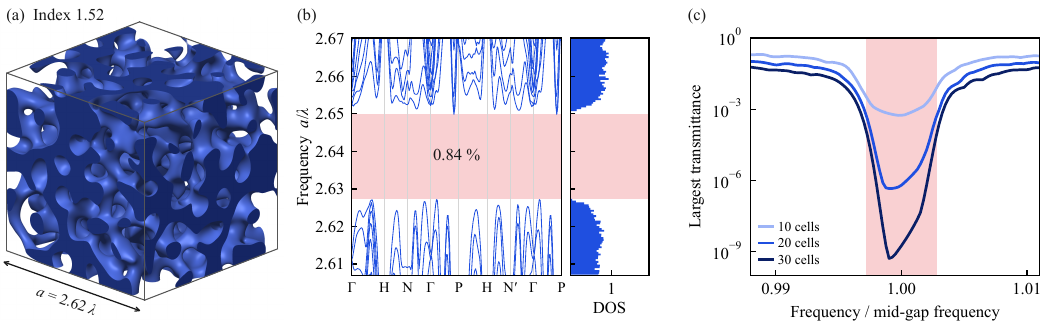}
\caption{\label{fig:poly}Crystal of index $1.52$ ($N=136$). (a) One cubic cell of edge $a=2.62\lambda$. (b) Band structure near the gap and density of states (DOS) as in Fig.~1(b) of the Letter. Complete gap shaded. The modes shown are about $0.5\%$ too high in frequency. (c) Transmission through slabs of $10$, $20$ and $30$ cubic cells, largest value among $100$ in-plane Bloch vectors. Shaded is the complete gap on the grid used in the time-domain calculation, of width $0.56\%$.}
\end{figure*}
For the polymers used in laser writing we take $n=1.52$~\cite{gissibl2017refractive} and find a gap of $0.84\%$ for a bcc crystal with $N=136$ and $a=2.62\lambda$, Fig.~\ref{fig:poly}. On the grid used for the slabs the complete gap is $0.56\%$ wide. At its center the transmission behind $30$ cells or $79$ wavelengths is $2\times10^{-9}$. For a gap at $1.55$ $\mu$m its width is $13$ nm.

For high-density polyethylene a refractive index $n=1.52$ and a loss tangent of $2.5\times10^{-4}$ have been measured, averaged over frequencies from $70$ to $1400$ GHz~\cite{eiben2026millimeter}. For $\lambda=3$ mm the cubic unit cell would have an edge of $7.9$ mm. Repeated displacements of $0.08$ mm close the gap and a drift of the mean surface position by $12$ $\mu$m shifts it by its width.
A slab of $20$ unit cells is $16$ cm or $52$ wavelengths thick, much less than the absorption length of polyethylene of about $400$ wavelengths, so that the gap should be observable in transmission under diffuse illumination.

\section{The crystal of index 1.40}\label{sec:c140}
The crystal of index $1.40$ has the bcc lattice, $N=208$ and $a=3.13\lambda$. The lower edge of the gap lies at $\Gamma$. The width of the gap is $0.05\%$ (Table~\ref{tab:grid}), and the covering of the Brillouin zone shows for the plane-wave model that a frequency in the gap is not reached by a mode at any Bloch vector (Table~\ref{tab:cover}).

\section{Narrow gaps near index 1.383}\label{sec:c1383}
\begin{table}
\caption{\label{tab:c1383}Width of the gap between bands 208 and 209 near index $1.383$, in percent of the frequency, at 48 Bloch vectors on grids of $M^3$ points per primitive cell. A negative value means that the bands overlap. For the limit the level at every Bloch vector is extrapolated in $1/M^2$ from the four finest grids.}
\begin{ruledtabular}
\begin{tabular}{lcc}
 & Index 1.3835 & Index 1.3833 \\ \hline
Pairs of coefficients & 23\,726 & 11\,271 \\
$M=96$ & $-0.0159$ & $-0.0216$ \\
$M=176$ & $-0.0003$ & $-0.0026$ \\
$M=192$ & $0.0013$ & $-0.0013$ \\
$M=224$ & $0.0030$ & $0.0005$ \\
$M=256$ & $0.0040$ & $0.0014$ \\
Limit & $0.0070$ & $0.0037$ \\
\end{tabular}
\end{ruledtabular}
\end{table}
With $N=208$ and the bcc lattice we continued the optimization at indices below $1.40$. Table~\ref{tab:c1383} lists two crystals with $a=3.16\lambda$ for which a gap remains in the limit of a fine grid. For each of them the whole Brillouin zone was searched at $9355$ Bloch vectors, which include a regular mesh of $27^3$ points reduced by symmetry, on grids with $M=64$ and $96$. The extrema closest to the edges were then followed on grids with $M=80$ and $112$. The widths extrapolated from these two steps are $0.008\%$ and $0.007\%$ for index $1.3835$ and $0.004\%$ and $0.005\%$ for index $1.3833$. Finally the levels at the 48 Bloch vectors closest to the edges were calculated on grids up to $M=256$. The gap opens at $M=192$ for index $1.3835$ and at $M=224$ for index $1.3833$, and its width in the limit is $0.007\%$ and $0.004\%$.

\begin{table}
\caption{\label{tab:pw1383}Width of the gap for index $1.3835$ at the same 48 Bloch vectors, in percent of the frequency, calculated with plane waves.}
\begin{ruledtabular}
\begin{tabular}{lcc}
Cut-off & Plane waves & Width \\ \hline
$5.0k_n$ & 13\,000 & $-0.0075$ \\
$5.5k_n$ & 17\,303 & $-0.0020$ \\
$6.0k_n$ & 22\,464 & $0.0007$ \\
$7.0k_n$ & 35\,672 & $0.0029$ \\
$8.0k_n$ & 53\,248 & $0.0041$ \\
$10.0k_n$ & 104\,000 & $0.0049$ \\
$12.0k_n$ & 179\,712 & $0.0058$ \\
$14.0k_n$ & 285\,376 & $0.0062$ \\
\end{tabular}
\end{ruledtabular}
\end{table}
\emph{Plane waves.} For index $1.3835$ the levels at the same 48 Bloch vectors were also calculated with plane waves at higher cut-offs (Table~\ref{tab:pw1383}). The matrix is not set up in this case. Its product with a vector is formed with fast Fourier transforms, and the inverse of the matrix of the permittivity is applied with conjugate gradients. The levels next to the gap are found with a block Davidson iteration.
At low cut-offs the bands overlap, since the errors of the two levels differ by more than the width of the gap. From $6k_n$ on the gap is open, and its width increases toward the limit of Table~\ref{tab:c1383}.

\emph{Covering of the zone.} For index $1.3835$ we covered the Brillouin zone at the cut-off $8k_n$ with $53\,248$ plane waves. A complete solution of this size at the center of every cube is too expensive. We therefore reduce the problem first. Let $M(\bm q)$ be the matrix of $A^\dagger A-E_0$ at the Bloch vector $\bm k+\bm q$, with three components for each plane wave. Its longitudinal parts are separate, and for the outer waves they are shifted to energies above $E_0$. The outer waves $o$ are those with $|\bm k+\bm G|>1.45k_n$ at the center $\bm k$ of a cube of side $(2\pi/a)/8$. In the whole cube the block $M_{oo}$ is larger than a positive number $\mu$, which follows from the smallest eigenvalue of $\Upsilon$ and the smallest $|\bm k+\bm q+\bm G|$ of these waves. The energy $E_0$ is then an eigenvalue only if the Schur complement of the about $950$ inner components is singular. For any matrix $W=(1,-Y)^{\rm T}$ this complement is
\begin{equation}
S(\bm q)=W^\dagger MW-R^\dagger M_{oo}^{-1}R,\qquad R=(MW)_o .
\end{equation}
We take $Y$ linear in $\bm q$, with coefficients for which $R$ vanishes up to second order in $\bm q$ except for the tolerance of the solution. The first term is then a polynomial of fourth degree in $\bm q$, which is calculated exactly, and the second term lies between zero and $R^\dagger R/\mu$, for which we calculate an upper limit in the whole cube.
The cubes are divided into cubes of side $(2\pi/a)/32$. At the center of each we diagonalize the polynomial and apply the test of Sec.~\ref{sec:cover} to its eigenvalues next to zero, with the terms of first and second order in the distance from the center and limits for the norms of all others.
The condition is satisfied in all 11\,440 cubes, with 247\,704 smaller cubes tested. No mode of the plane-wave model therefore lies at $E_0=0.738057$ at any Bloch vector. By the threefold axis and by time reversal the cubes cover one sixth of the reciprocal cell. The set of $53\,248$ waves itself has the threefold symmetry except for $37$ waves of its outermost shell; in the other parts of the cell the model contains the set turned accordingly. At this cut-off, unlike that of Table~\ref{tab:cover}, the gap is open at the limiting Bloch vectors, with about $60\%$ of its width in the limit, and the width increases further with the number of plane waves (Table~\ref{tab:pw1383}). The calculation was done in double precision with an allowance for rounding, not with interval arithmetic. For index $1.3833$ the result is that of the search at discrete Bloch vectors.

\section{Doubled unit cells}\label{sec:double}
\begin{figure*}
\includegraphics[width=\textwidth]{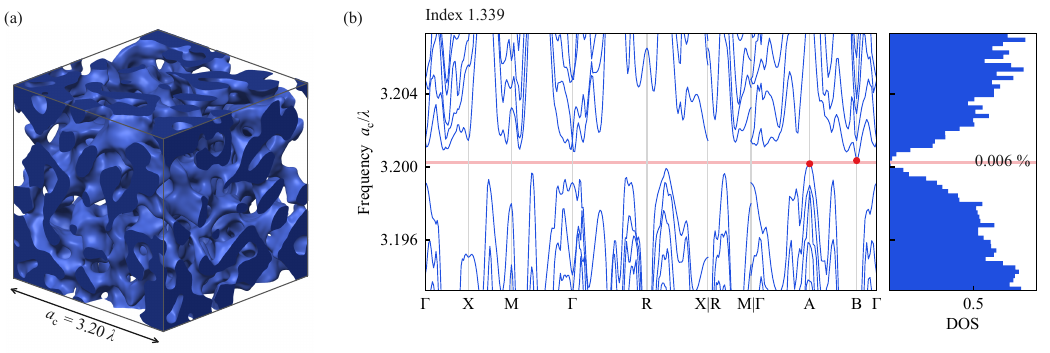}
\caption{\label{fig:c416}Crystal of index $1.339$ with the simple cubic lattice and $N=416$. (a) One cubic cell of edge $a_{\rm c}=3.20\lambda$. (b) Band structure near the gap and density of states (DOS) as in Fig.~1(b) of the Letter, on an enlarged frequency scale. The modes were calculated with plane waves, the band structure at the cut-off $5k_n$ and the DOS on a mesh of $20^3$ Bloch vectors at $4k_n$. The levels below and above the gap are scaled by about $0.01\%$ so that its edges agree with those at the highest cut-off of Table~\ref{tab:double}. The shaded gap has a width of $0.006\%$. The last part of the path passes through the Bloch vectors of its edges (dots), the maximum of the lower band at A, $(-0.356,-0.328,0.480)$, and the minimum of the upper band at B, $(-0.024,0.026,0.231)$, in units of $2\pi/a_{\rm c}$. The mesh of the DOS does not contain A and B, so that the DOS vanishes in a slightly wider interval.}
\end{figure*}
\begin{figure*}
\includegraphics[width=\textwidth]{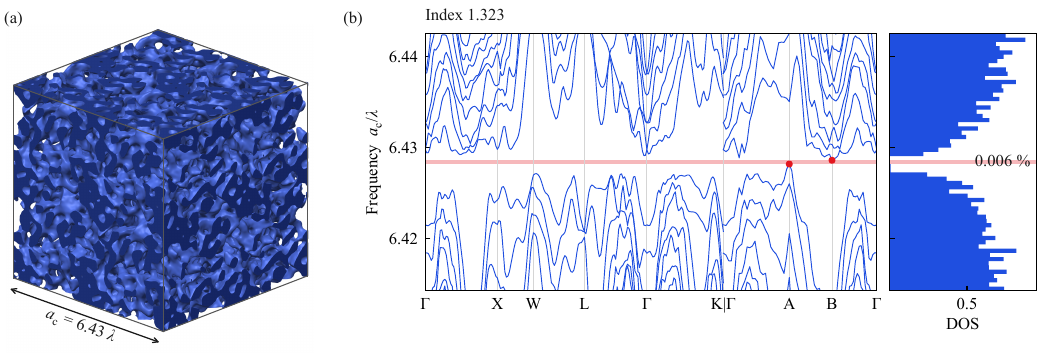}
\caption{\label{fig:c832}Crystal of index $1.323$ with the fcc lattice and $N=832$. (a) One cubic cell of edge $a_{\rm c}=6.43\lambda$, which contains four primitive cells. (b) Band structure and DOS as in Fig.~\ref{fig:c416}, at the cut-off $4k_n$, for the DOS on a mesh of $16^3$ Bloch vectors. The shaded gap has a width of $0.006\%$. A is at $(-0.738,-0.125,0.525)$ and B at $(-0.619,0.019,-0.038)$, in units of $2\pi/a_{\rm c}$.}
\end{figure*}
A crystal with the bcc lattice and $N=208$ can also be described in larger cells. The cubic cell of edge $a$ contains two primitive cells of the bcc lattice. As the primitive cell of a simple cubic lattice it has $416$ bands below the same gap. The primitive cell of an fcc lattice with a cubic cell of edge $2a$ contains four of the original cells and has $832$ bands below the gap. The reciprocal lattices of the larger cells contain the original vectors and additional ones between them. The coefficients of the level function at the additional vectors vanish for the original crystal and are new design variables. The overlap $D$ is $3.71$, $3.47$ and $2.96\%$ for $N=208$, $416$ and $832$.

The search with $N=416$ started from crystals with $N=208$, and that with $N=832$ from the best crystals with $N=416$. The new coefficients were given small random values, in several runs of different size, and the threefold axis was kept. Each step followed Sec.~\ref{sec:search}, with a search of the whole zone of the larger cell. All components with $|\bm G|\le3.0\times2k_n$ were included, which gives $22\,512$ pairs of coefficients for $N=416$ and $44\,968$ for $N=832$. The cut-off of the plane waves was $2.6k_n$ in the last stages. Figures~\ref{fig:c416} and \ref{fig:c832} show the crystals with the lowest index for $N=416$ and $832$.

\begin{table}
\caption{\label{tab:double}Width of the gap of the crystals with doubled cells, in percent of the frequency, calculated with plane waves at different cut-offs. The zone was searched at the cut-off $2.6k_n$. At the lowest cut-off listed for each crystal the levels were calculated at all extrema found close to the edges ($76$ to $162$ Bloch vectors), and at the higher ones at the $56$ to $76$ of them closest to the edges. For the index $1.3388$ the widths are those at the two Bloch vectors that limit the gap, after further refinement.}
\begin{ruledtabular}
\begin{tabular}{lccccc}
 & \multicolumn{3}{c}{$N=416$, sc} & \multicolumn{2}{c}{$N=832$, fcc} \\
Cut-off & $1.444$ & $1.341$ & $1.3388$ & $1.444$ & $1.3230$ \\ \hline
$4k_n$ & -- & -- & -- & -- & 0.0121 \\
$5k_n$ & 0.526 & 0.0125 & 0.0053 & 0.525 & 0.0074 \\
$6k_n$ & 0.524 & 0.0118 & -- & 0.525 & 0.0065 \\
$7k_n$ & 0.524 & -- & -- & 0.524 & 0.0064 \\
$8k_n$ & 0.523 & 0.0127 & 0.0054 & -- & -- \\
$9k_n$ & -- & 0.0131 & -- & -- & -- \\
\end{tabular}
\end{ruledtabular}
\end{table}
Table~\ref{tab:double} lists the widths for the index of silica and for the lowest indices. At the index of silica the width is $0.52\%$ for both values of $N$, compared with $0.375\%$ for $N=208$. In the silica crystal with $N=416$ the solid fills $40.3\%$ of the volume, and solid and air each form one connected network that extends in all three directions. With $N=416$ the gap stays open down to the index $1.3388$, and with $N=832$ down to $1.3230$. The geometry of the last crystal was optimized at the index $1.319$. Its Bloch vectors in Table~\ref{tab:double} include meshes with the spacing $2\pi/(80a_{\rm c})$ around the outermost extrema. For $N=208$ the widths at the indices $1.40$ and $1.4142$ in Fig.~1(e) and Fig.~3(a) of the Letter are $0.067\%$ and $0.148\%$. They belong to crystals that were optimized further with $23726$ independent coefficients, more than in the crystals of Table~\ref{tab:grid}. The widths were calculated with $104000$ plane waves at the Bloch vectors of the outermost extrema found in the search of the zone; with $22464$ and $53248$ plane waves they are $0.068\%$ and $0.066\%$ at the index $1.40$, and $0.149\%$ and $0.145\%$ at $1.4142$. The covering of the zone was not repeated for these two crystals. The curves in Fig.~1(e) and Fig.~3(a) have the form $A(n-n_0)$, where $A$ and $n_0$ were fitted to the logarithm of the widths separately for each $N$; for $N=832$ the curve passes through the two calculated points. The widths for $N=208$ deviate from the fit by up to $26\%$.

\begin{table}
\caption{\label{tab:dblgrid}Width of the gap of the crystals with doubled cells on grids of $M^3$ points per primitive cell, in percent of the frequency. A negative value means that the bands overlap. For the limit the level at every Bloch vector is extrapolated in $1/M^2$ from all grids listed.}
\begin{ruledtabular}
\begin{tabular}{lcccc}
 & \multicolumn{2}{c}{$N=416$, sc} & \multicolumn{2}{c}{$N=832$, fcc} \\
$M$ & $1.444$ & $1.3388$ & $1.444$ & $1.3230$ \\ \hline
128 & 0.521 & -- & -- & -- \\
160 & 0.523 & $-0.0006$ & 0.518 & -- \\
192 & -- & 0.0015 & 0.522 & 0.0060 \\
200 & 0.524 & -- & -- & -- \\
216 & -- & -- & -- & 0.0068 \\
224 & -- & 0.0026 & -- & -- \\
240 & -- & -- & 0.526 & -- \\
256 & -- & 0.0035 & -- & 0.0075 \\
288 & -- & -- & -- & 0.0079 \\
Limit & 0.526 & 0.0060 & 0.527 & 0.0093 \\
\end{tabular}
\end{ruledtabular}
\end{table}
\emph{Real-space grid.} The gaps of four crystals of Table~\ref{tab:double} were also calculated on the real-space grid of Sec.~\ref{sec:bands} (Table~\ref{tab:dblgrid}), at the $64$ Bloch vectors closest to the edges in the plane-wave calculation for the two lowest indices and at $32$ and $31$ for silica. Only the levels next to the gap were iterated, with a block Davidson method. For the crystal of index $1.3835$ this program reproduces the levels of the program used for Table~\ref{tab:c1383} within $3\times10^{-7}$ in energy. All four gaps are open on the finest grids, and their widths increase toward the limit. For silica the limits agree with the plane-wave widths of Table~\ref{tab:double} within $0.004$ percentage points. At the two lowest indices we also increased the number of plane waves at the Bloch vectors that limit the gap. For the index $1.3388$ the width is $0.0055$, $0.0059$ and $0.0062\%$ at the cut-offs $10k_n$, $11k_n$ and $12k_n$, close to the limit of the grid, $0.0060\%$. For $1.3230$ it is smallest at $7k_n$ and increases again to $0.0076$, $0.0081$ and $0.0085\%$ at $8k_n$, $9k_n$ and $10k_n$, toward the limit of the grid, $0.0093\%$. Both methods thus give an open gap at both indices.

For these two crystals the whole zone was also searched on the grid, with $M=256$ for $N=416$ and $M=288$ for $N=832$, on a mesh of $24^3$ Bloch vectors, of which $2314$ remain after reduction by symmetry. No level lies inside the gap of Table~\ref{tab:dblgrid}. To connect the mesh with the covering of the zone below, we calculated the levels at the same Bloch vectors with plane waves at the cut-offs of the covering. They lie above those of the grid by $1.2$ to $2.2\times10^{-4}$ in energy for $N=416$ and by $1.4$ to $2.5\times10^{-4}$ for $N=832$. For $N=832$ the gap of the plane-wave model is $1.9\times10^{-4}$ wide and stays open if its lower edge is shifted by the smallest and its upper edge by the largest of these differences. For $N=416$ the gap of the model, $0.8\times10^{-4}$, is narrower than the variation of the difference, and the result also rests on the search for the extrema: the $64$ Bloch vectors include all extrema within $1.9\times10^{-4}$ of the edges, which is more than the variation of the difference, $1.0\times10^{-4}$.

\begin{table*}
\caption{\label{tab:cov2}Covering of the Brillouin zone for the crystals with doubled cells. $E_0$ is the energy that is excluded. The sides of the cubes are given in units of $2\pi/a_{\rm c}$, where $a_{\rm c}$ is the edge of the cubic cell of the lattice.}
\begin{ruledtabular}
\begin{tabular}{lccccc}
 & \multicolumn{3}{c}{$N=416$, sc} & \multicolumn{2}{c}{$N=832$, fcc} \\
 & $1.444$ & $1.341$ & $1.3388$ & $1.444$ & $1.3230$ \\ \hline
Cut-off & $5k_n$ & $5k_n$ & $5k_n$ & $4k_n$ & $4k_n$ \\
Plane waves & 25\,912 & 25\,912 & 25\,912 & 26\,565 & 26\,565 \\
$E_0$ & 0.704016 & 0.757551 & 0.758266 & 0.702900 & 0.764810 \\
Larger cubes & 88 & 88 & 88 & 86 & 86 \\
Their side & 1/8 & 1/8 & 1/8 & 1/5 & 1/5 \\
Smaller cubes & 5632 & 5632 & 1264 & 688 & 2472 \\
Smallest side & 1/32 & 1/32 & 1/64 & 1/10 & 1/20 \\
\end{tabular}
\end{ruledtabular}
\end{table*}
\emph{Covering of the zone.} For the crystals of Table~\ref{tab:cov2} we covered the Brillouin zone by the method of Sec.~\ref{sec:c1383}, with the Schur complement calculated once for each of the larger cubes in the table. The inner components are those with $|\bm k+\bm G|\le1.45k_n$ for $N=416$ and $1.3k_n$ for $N=832$. The number of plane waves is the one closest to $(N/2)(k_{\rm c}/k_n)^3$, with the cut-off $k_{\rm c}$, that ends with a complete shell, so that the set is invariant under the threefold axis and time reversal. The larger cubes contain one of each set that is related by reciprocal lattice vectors, time reversal and the threefold axis. They were divided into smaller cubes until the condition was satisfied in all of them. No mode of the plane-wave model therefore lies at $E_0$ at any Bloch vector. As in Sec.~\ref{sec:cover}, $E_0$ lies in the gap of the model at the cut-off of the covering. At higher cut-offs both edges shift by nearly the same amount, so that $E_0$ need not lie in the gap in the limit.

\bibliography{refs}